\documentclass[american,letterpaper,nofootinbib,aps,pra,reprint,tightenlines,superscriptaddress,twocolumn,twoside,longbibliography,dvipsnames]{revtex4-2}
\pdfoutput=1

\usepackage{XCharter}
\usepackage[T1]{fontenc}
\usepackage{mathptmx}
\usepackage[framemethod=tikz]{mdframed}
\usepackage{amsmath,amsthm,amssymb,mathrsfs,physics}
\usepackage{slashed}
\usepackage{graphicx}
\usepackage[export]{adjustbox}
\usepackage{multirow, makecell}
\usepackage{hyperref}
\usepackage{enumitem}
\hypersetup{colorlinks=true,citecolor=red,linkcolor=NavyBlue,urlcolor=NavyBlue}
\usepackage[caption=false]{subfig}
 
\usepackage{natbib}

\usepackage{relsize}
\usepackage{footmisc}
\usepackage[left=1.55cm,right=1.55cm,top=1.6cm,bottom=1.56cm]{geometry}
\usepackage[most]{tcolorbox}
\usepackage{longtable}
\usepackage{orcidlink}
\usepackage{algorithm, algpseudocode}

\newcommand{\Ftel}{F^{\text{tel}}_{\text{avg}}}

\newcommand{\lrtb}[1]{\left[#1\right]}
\newcommand{\lrfb}[1]{\left(#1\right)}
\newtheorem{theorem}{Theorem}
\newtheorem{corollary}{Corollary}

\begin{document}

\title{Positional Entanglement Distillation in a Linear Quantum Repeater Network}

\author{Souvik Chatterjee\,\orcidlink{0009-0000-6516-9040}}
\email{souvik.chatterjee@tcgcrest.org}
\thanks{Equal contribution}
\affiliation{Center for Quantum Engineering, Research, and Education,
TCG CREST, Bidhan Nagar, Kolkata - 700091, India.}

\author{Soumit Roy\,\orcidlink{0009-0002-4579-0491}}
\email{soumit.roy@research.iiit.ac.in}
\thanks{Equal contribution}
\affiliation{Centre for Quantum Science and Technology,\\
International Institute of Information Technology, Hyderabad 500032, India.}

\author{Indranil Chakrabarty\,\orcidlink{0009-0001-0415-0431}}
\email{indranil.chakrabarty@iiit.ac.in}
\affiliation{Centre for Quantum Science and Technology,\\
International Institute of Information Technology, Hyderabad 500032, India.}
\affiliation{Center for Security, Theory and Algorithmic Research, 
International Institute of Information Technology, Hyderabad 500032, India}

\author{Pankaj Agrawal\,\orcidlink{0000-0003-3148-3087}}
\email{pankaj.agrawal@tcgcrest.org}
\affiliation{Center for Quantum Engineering, Research, and Education,
TCG CREST, Bidhan Nagar, Kolkata - 700091, India.}

\begin{abstract} 
In this article, we introduce the concept of positional entanglement distillation for the first time in quantum information theory. With the introduction of the average teleportation fidelity (a global metric) \cite{mylavarapu2025}, there can be multiple possibilities for
choosing the distillation location to improve the resourcefulness of the network. We introduce two models of distillation allocation based on the resource constraints and name them the restricted-user distillation model (RUDM) and the open-user distillation model (OUDM). We identify the optimal distillation location within each of these models to maximize the average teleportation fidelity. We find that OUDM outperforms RUDM for the same number of resource states, which is also reflected in the distillation cost as the size of the network grows. We examine how these models behave when we are focusing on the average teleportation fidelity of a subset of key users (nodes) in the linear quantum network. Interestingly, we find that RUDM works better for the subset with smaller cardinality. In particular, if we consider the end-to-end pair (worst pair of the network), RUDM gives better quantum advantage than OUDM.
Our results open up a new direction of research in the context of position-based distillation strategies in a quantum network.
\end{abstract}

\maketitle

\section{Introduction}
\noindent Quantum entanglement is not only a resource in carrying out various information processing tasks \cite{bennett1993teleporting,chakrabarty2010teleportation,chakrabarty2011deletion,adhikari2008quantum,sohail2023teleportation,agrawal2002probabilistic,singh2024controlled,adhikari2010probabilistic,pati2000minimum,bennett2005remote,bennett1992communication,patro2017non,pati2007185}, it can also act as a key component in establishing quantum network \cite{briegel1998quantum,stephenson2020}. Starting from trusted repeater based quantum network \cite{aspelmeyer2003long,bedingtonprogress,briegel1998quantum,duan2001long,gour2004remote,sazim2013study} to establish quantum key distribution (QKD) \cite{BENNETT20147,ekert1991quantum,Bennett1992qkd}, the researchers are gradually moving towards the entanglement based advanced quantum networks experimentally on various test beds \cite{stephenson2020, Krutyanskiy2019, krutyanskiy2023, Krutyanskiy2023may, Schupp2021,Bernien2013, Humphreys2018,Liu2021, Lago-Rivera2021, Ruskuc2025,Chin2007, Yuan2008, Yu2020}, despite having universal limitations \cite{neumann2025no,bauml2015limitations,das2021qkd}. These quantum networks are believed to have sufficient coherence time to carry out tasks like quantum teleportation in a distributed manner between any pair of source and target \cite{mylavarapu2025,roy2026enhancing,roy2026teleportation}.\\
Quantum teleportation, being the process of sending an unknown qubit from one location to another \cite{bennett1993teleporting}, is something that a user can wish to carry out from one node to another in well-established quantum networks with different topological structures. One of the bottlenecks in a ground-to-ground repeater network to sustain teleportation is the inadequate development of quantum memory \cite{azuma2023quantum, maiti2026}. Many researches are carried out in this process experimentally to create different generations of repeaters \cite{briegel1998quantum,kok2003construction,jiang2009quantum,munro2010quantum,fowler2010surface,munro2012quantum}. It is important to note that a link or a shared state between two nodes is said to be useful for teleportation if the the teleportation fidelity is greater than $\frac{2}{3}$ which happens to be the classical limit of teleportation \cite{horodecki1996teleportation}. 
%
%
Not all entangled states are useful for teleportation and there are examples of such states \cite{horodecki1996teleportation,chakrabarty2010teleportation,chakrabarty2011deletion,adhikari2008quantum}. To detect states that are useful for teleportation, there are teleportation witness operators \cite{ganguly2011entanglement}. Interestingly, this notion of advantage can be extrapolated in the context of a quantum network \cite{mylavarapu2025,mylavarapu2023entanglement,roy2026teleportation}.\\ 
%
%
For a repeater-based network to establish entanglement between distant nodes, one needs to perform entanglement swapping \cite{bose1998multiparticle,bose1999purification, pan1998experimental,ghosal2025repeater,alimuddin2026entanglement} at the intermediate nodes acting as repeater stations. This process enables the distribution of entanglement across the network, commonly referred to as entanglement distribution \cite{briegel1998quantum, purif_dur_review, Perseguers2013}. With swapping, we can establish long-range entanglement links from elementary links between the nodes  \cite{briegel1998quantum}. This connects the short-range entanglement and teleportation fidelity with long-range teleportation fidelity \cite{sazim2013study, gour2004remote, guerra2025entanglement}.
%
%
In this context, the network's ability to perform the distributed task can be an important metric when  establishing quantum networks. For the quantum teleportation task, such a metric \cite{mylavarapu2025,roy2026teleportation} is already being introduced and evaluated for different topologies of networks (both loopless and looped).\\
The maximally entangled (ME) state (or the Bell state) can be introduced to increase the resourcefulness of the network. An ME state can be generated through entanglement distillation \cite{bennett1996purification, deutsch1996, bennett1996error}, in which multiple copies of an arbitrary entangled state $\rho$ are transformed into a smaller number of approximately pure ME states using only local operations and classical communication (LOCC). This process plays a crucial role in quantum communication \cite{Chen2017, Hu2021communication, Winnel2022}. One of the key findings of the earlier work \cite{mylavarapu2025} is that the position of a maximally entangled state plays a significant role in enhancing the average teleportation fidelity. However, the question of how to identify the optimal placement of ME states (in other words, the optimal location for entanglement distillation) remains unexplored. Additionally, in a near-term quantum network, entanglement distillation is a limited resource as it requires quantum memories and relies on LOCC between neighbouring nodes. Therefore, it is cumbersome to distil every link of the network, and therefore the question remains about how a limited distillation capability should be deployed.\\
In this article, we introduce the concept of positional entanglement distillation for the first time in quantum information theory. This is because there are multiple possibilities for choosing the distillation location while enhancing the average teleportation fidelity (global metric) of the network. 
To address this, we consider two different models (strategies) based on the availability of distillation resources in a linear quantum network (LQN). These are the restricted-user distillation model (RUDM) and the open-user distillation model (OUDM). 
By identifying optimal distillation locations within each of these models, we aim to maximize the fidelity gains.  We observe that OUDM outperforms RUDM if the total number of resources is the same. Moreover, we also analyze the distillation cost and how it scales when the size of the network grows. Interestingly, we also consider a subset of key and influential users in LQN and study these strategies to enhance the average teleportation capabilities within these subsets. We observe that as the total number of key users decreases, the RUDM tends to give better average teleportation fidelity than OUDM.\\
The article is organized as follows. In Sec.~\ref{sec:preliminaries}, we introduce the preliminary concepts, including the quantum network model, the entanglement distribution scheme, teleportation fidelity, and entanglement distillation. Sec.~\ref{sec:position_distillation} presents two different models of positional entanglement distillation and derives the corresponding average teleportation fidelities. In Sec.~\ref{sec:optimized_distillation}, we discuss the optimization of distillation locations for each model and establish the associated theorems. Additionally, we build a connection between the two models and compare them. Sec.~\ref{sec:distillation_cost} presents the distillation cost analysis and determines the cutoff number of ME states required to achieve quantum advantage in a linear quantum network for both models. Sec.~\ref{sec:subsets} describes the scenario of how distillation models affect the average teleportation fidelity when a subset of nodes (key users) is considered. Finally, we summarize our findings and conclude the article in Sec.~\ref{sec:conclusion}.

\section{Preliminaries}
\label{sec:preliminaries}
\noindent In this section, we briefly explain all the related concepts that are relevant to this article. At first, we describe the linear quantum network model that we are considering. After that, we present the entanglement distribution scheme to connect two nodes and, consequently, extend the scheme to connect two distant nodes, which establishes an end-to-end entangled channel. Using this channel, we can implement different types of protocols, for example, quantum teleportation. Finally, we conclude this section by describing the metric, average teleportation fidelity, which is a measure of the resourcefulness of a quantum network. 

\subsection{Quantum Network Framework and a Linear Quantum Network (LQN)}
\noindent Let us consider a quantum network $\mathcal{G}_Q(N,E)$ with $N$ number of nodes and $E$ number of edges, which represents the physical channels present in the network. We denote $\mathbb{V}=\{v_1,v_2, \hdots, v_N\}$ as the set of nodes and $\mathbb{E}=\{e_1,e_2,\hdots,e_E\}$ as the set of edges. Also, $e_i = (v_i,v_{i+1})$ represents an established edge between node $v_i$ and $v_{i+1}$. The heralded entanglement generation \cite{Forbes2025} can be implemented to generate the entangled links between any two nodes. In a real network based on photonic qubits, certain parameters like detector efficiency, the likelihood of a photon being emitted in the correct mode, the attenuation losses in the fibre, etc., can alter the success probability of establishing a link between them \cite{Ferreira2024}. 
Finally, we model the successfully generated link as a Werner state with the visibility factor $p$, given by
\begin{eqnarray}
	\rho_W(p) = (1-p)\frac{\mathbb{I}}{4}+p\dyad{\Psi^-}.
	\label{eq:werner}
\end{eqnarray}
Here, $\ket{\Psi^-}=\frac{1}{\sqrt{2}}(\ket{01}-\ket{10})$. This state is entangled for $p>\frac{1}{3}$. This state is the result of a depolarising channel, where $p$ is the probability that the state stays unchanged and $1-p$ is the probability that the state becomes maximally mixed or completely noisy. In real network scenarios, $p$ varies across edges \cite{Ferreira2024} and follows a distribution $p\in[0,1]$.\\
A network configuration in which the nodes are connected successively in a series to form a linear chain is known as a linear network. This topology is frequently used in small or temporary networks and allows information to flow through intermediary devices. Based on this underlying structure, we consider the quantum counterpart of this network, $\mathcal{L}_Q(N)$, which is a linear quantum repeater network (LQN).
Nonetheless, we assume a uniform value of $p$ across the LQN for simplicity.

\subsection{Entanglement Distribution Scheme in a LQN}
\begin{figure}[h]
	\centering
	\includegraphics[width=0.8\linewidth]{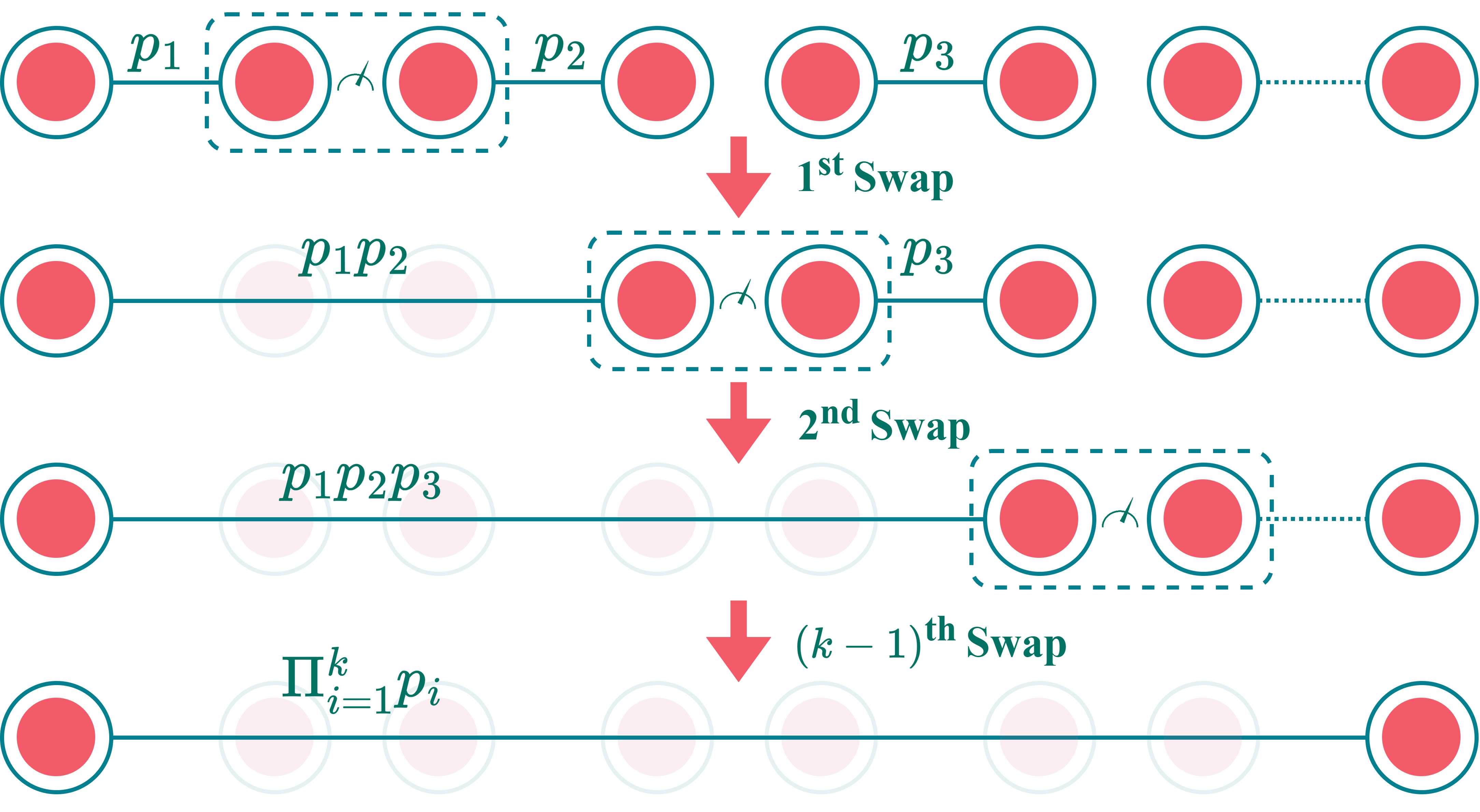}
	\caption{Entanglement Swapping Scenario: Initially, there is no direct connection between the first and last nodes. The intermediary repeater nodes are linked, nevertheless. There will eventually be a connection between the end nodes following a series of swaps.}
	\label{fig:ES}
\end{figure}

\noindent In a quantum network, two nodes are interconnected through at least one route comprising several intermediary repeater nodes. Therefore, in a complex quantum network, the distribution of end-to-end entanglement utilizes the application of quantum operations such as entanglement swapping \cite{briegel1998quantum} and entanglement purification \cite{deutsch1996}. To allocate the entanglement, we select entanglement swapping (ES) amongst intermediate quantum repeater nodes.\\
ES is a LOCC protocol that establishes entanglement between two parties that are not initially connected and also serves as a necessary protocol to create the long distance entanglement in a quantum network. The simplest ES scheme involves three parties initially, namely Alice, Bob and Charlie. At first, Alice and Bob share an ME state  $\ket{\Phi^+}_{AB_1}$. Similarly, Charlie share $\ket{\Phi^+}_{B_2C}$ with Bob. Now, if Bob performs two-qubit Bell-state measurements on his qubits $B_1$ and $B_2$, Alice and Charlie will end up with an ME state depending upon the measurement outcomes on Bob's side
\begin{eqnarray}
	\ket{\Phi^+}_{B_1B_2} &\rightarrow& \ket{\Phi^+}_{AC},\nonumber\\
	\ket{\Psi^+}_{B_1B_2} &\rightarrow& X_C\ket{\Phi^+}_{AC},\nonumber\\
	\ket{\Phi^-}_{B_1B_2} &\rightarrow& Z_C\ket{\Phi^+}_{AC},\nonumber\\
	\ket{\Psi^-}_{B_1B_2} &\rightarrow& Z_CX_C\ket{\Phi^+}_{AC}.
\end{eqnarray}
Here, $X$ and $Z$ are the Pauli Operators. Now, instead of the ME state, they can have the Werner state with different visibility factors $p_1$ and $p_2$, respectively. So, after the first swap, the state between Alice and Charlie will become \cite{mylavarapu2023entanglement, sen2005entanglement}
\begin{eqnarray}
	\rho_W(p_1p_2) = (1-p_1p_2)\frac{\mathbb{I}}{4}+p_1p_2\dyad{\Psi^-}.
	\label{eq:2werner}
\end{eqnarray}
Now, we can extend this idea for a larger network scenario as demonstrated in Fig.~\ref{fig:ES}. Here, we consider that there is a path from source node $v_S$ to target node $v_T$ and each edge is a Werner state with a different visibility factor $p_i$. To connect $v_S$ and $v_T$, $k-1$ number of swaps are applied. The resultant state after the $(k-1)$\textsuperscript{th} swap is
\begin{eqnarray}
	\rho_W(p) = (1-\Pi_{i=1}^{k} p_i)\frac{\mathbb{I}}{4}+\Pi_{i=1}^{k} p_i\dyad{\Psi^-}.
\end{eqnarray}
The resultant visibility of the post-swapped state is lower than that of the initial states along the edges. Consequently, the quality of the disseminated entangled state reduces as a result of ES. In the case of an unsuccessful swap, a subsequent effort may be undertaken to establish the connection.

\subsection{Teleporation Fidelity and Quantum Advantage}
\noindent In the case of quantum teleportation, the sender and the receiver can achieve perfect teleportation if they share an ME state \cite{bennett1993teleporting}. Sending a qubit with a non-maximally entangled resource is nevertheless possible even in the absence of an ME state \cite{agrawal2002probabilistic}. Here, the teleportation fidelity can be used to measure a two-qubit system's or state's ability to function as a teleportation resource \cite{horodecki1996teleportation}. For a general two-qubit mixed state,
\begin{equation}
	\rho= \frac{1}{4}\lrfb{\mathbb{I}\otimes \mathbb{I} +\sum_{i=1}^3 r_i \sigma_i \otimes \mathbb{I} + \sum_{j=1}^3 s_j \mathbb{I} \otimes \sigma_j +\sum_{i,j=1}^3 t_{ij} \sigma_i \otimes \sigma_j},  
\end{equation}
the teleportation fidelity is given by 
\begin{eqnarray}
	F^{\max}(\rho)=\frac{1}{2}\left[1+\frac{1}{3}N(\rho)\right],
\end{eqnarray}
where $N(\rho)= \Tr(\sqrt{T^{\dagger}T})$, with $t_{ij}= \Tr[\rho(\sigma_i \otimes \sigma_j)]$ being the elements of correlation matrix $T$ and $\sigma_i$ being the Pauli matrices. Here, $r_i$ and $s_j$ are the local Bloch vectors. The concept of quantum advantage derives from the fact that the fidelity of the teleported state can be more than it would be in a classical setting without an entangled state. Interestingly, the maximum fidelity that can be achieved classically is $\frac{2}{3}$ \cite{horodecki1996teleportation}. Consequently, the shared entangled states that allow us to get a teleportation fidelity higher than $\frac{2}{3}$ can be referred to as a resource and exhibit quantum advantage. Now, for a Werner state of the form Eq.~\eqref{eq:werner}, $F^{\max}(\rho_W) = \frac{1}{2}(1+p)$. Hence, it shows quantum advantage when $p>\frac{1}{3}$.

\subsection{The Average Teleportation Fidelity}
\noindent For a repeater-based network to establish entanglement between distant nodes, one needs to perform ES at the intermediate nodes acting as repeater stations. If we model each state as a Werner state parametrized by the parameter $p$, then the final state after $(k-1)$ intermediate swaps will result in a state like Eq.~\eqref{eq:werner}. Hence, the teleportation fidelity is given by $F^{\max}=\frac{1}{2}(1+p^{k})$. For non-uniform $p_i$, the teleportation fidelity of the final link will be
\begin{eqnarray}
    F^{\max} = \frac{1}{2}\lrfb{1+\prod_{i=1}^{k} p_i}.   
\end{eqnarray}
To determine the average fidelity of teleportation of the whole quantum network as described in \cite{mylavarapu2025}, we take the average of the teleportation fidelities of all possible source-target pairs. If $v_S$ and $v_T$ are connected via multiple paths, we choose the path $\mathcal P_{\rm max}$ with the maximum teleportation fidelity. Finally, we achieve the average of the highest-achievable teleportation fidelity by taking the average of $F^{\rm max}_{{\rm ST},\mathcal P_{\rm max}}(\rho)$ over all possible combinations of $v_S$ and $v_T$ (i.e., any pair of nodes can be the source and the target). For loopless networks (like in the context of this article),
\begin{equation}
	\Ftel(\rho) = \langle F^{\rm max}_{{v_Sv_T},\mathcal P_{\rm max}}(\rho)\rangle_{{v_Sv_T}}= \langle F^{\rm max}_{\mathcal P}(\rho)\rangle_{\mathcal P}.   
\end{equation}
Since different topologies have different path lengths, the expression for the average of maximum teleportation fidelity will be different for different topologies. The effective procedure suggested in \cite{ghosal2025repeater} can be used to carry out the best teleportation fidelity when the intermediate links are not Werner states but rather any other noisy state.\\
Let us consider a LQN $\mathcal{L}_Q(N)$, where all links are modeled as Werner states with the same visibility parameter $p$. The $\Ftel$ for this network is \cite{mylavarapu2025}
\begin{eqnarray}
	\Ftel(N,p) = \frac{2}{N(N-1)}\sum_{j=1}^{E}(N-j)\mathcal{F}_j,
	\label{eq:ftel_chain}
\end{eqnarray}
where $\mathcal{F}_j = \frac{1}{2}(1+p^j)$. 

\subsection{Entanglement Distillation and Resourcefulness of Quantum Network}
\label{subsec:distillation}
\noindent In a real quantum network, the links between nodes are noisy, and the noise accumulates with every swap, as seen from $\mathcal{F}_j=\frac{1}{2}(1+p^j)$ in Eq.~\eqref{eq:ftel_chain}. The entanglement distillation \cite{bennett1996purification, deutsch1996, bennett1996error, purif_dur_review} can be implemented to enhance the output fidelity and meet the expected fidelity requirement. In this process, two parties have $n$ copies of an entangled state. They use local operations and classical communication (LOCC), to turn these copies into $m$ ($m \ll n$) copies of a state that is close to a maximally entangled state. The amount of pure state entanglement that can be extracted from a bipartite state $\rho$ in the limit of many copies is called the distillable entanglement, denoted by $E_D$. This quantity measures the highest rate at which entanglement can be distilled asymptotically. It is defined as the possible limit of $m/n$ as $n$ goes to infinity.\\
In this article, we focus on a distillation protocol where the goal is to convert $n$ Werner pairs, denoted as $\rho_W(p)$, which are located on an edge, into one ME link. We therefore define the yield \cite{bennett1996purification}, which quantifies the obtained ME links we get per input Werner pair. The yield is given by,
\begin{eqnarray}
    Y(\rho_W) = \frac{1}{n}.
    \label{eq:yield}
\end{eqnarray}
Here, $Y$ refers to the yield of the finite-copy distillation protocol. On the other hand, $E_D(\rho_W)$ describes the distillable entanglement of the Werner state in the asymptotic limit. Therefore $0\le Y \le E_D$.
A Werner state is distillable whenever it is entangled, that is when its fidelity $f=(1+3p)/4$ satisfies $f>1/2$ \cite{bennett1996purification}. In this work, we assume that the distillation process produces a ME link. Replacing one Werner link in a path of length $\ell$ with an ME link increases the teleportation fidelity from $\mathcal{F}_\ell$ to $\mathcal{F}_{\ell-1}$, giving a fidelity gain of $\frac{1}{2}(1-p)p^{\ell-1}$. This fidelity gain is maximum for $\ell=1$. Additionally, the gain decreases as the path length increases. Furthermore, the distilled ME link is consumed during the entanglement swapping procedure of the session that uses it. Consequently, an edge must supply one ME link for each session in which the edge is used.
%
%
%
\begin{figure*}
	\centering
	\includegraphics[width=0.47\textwidth]{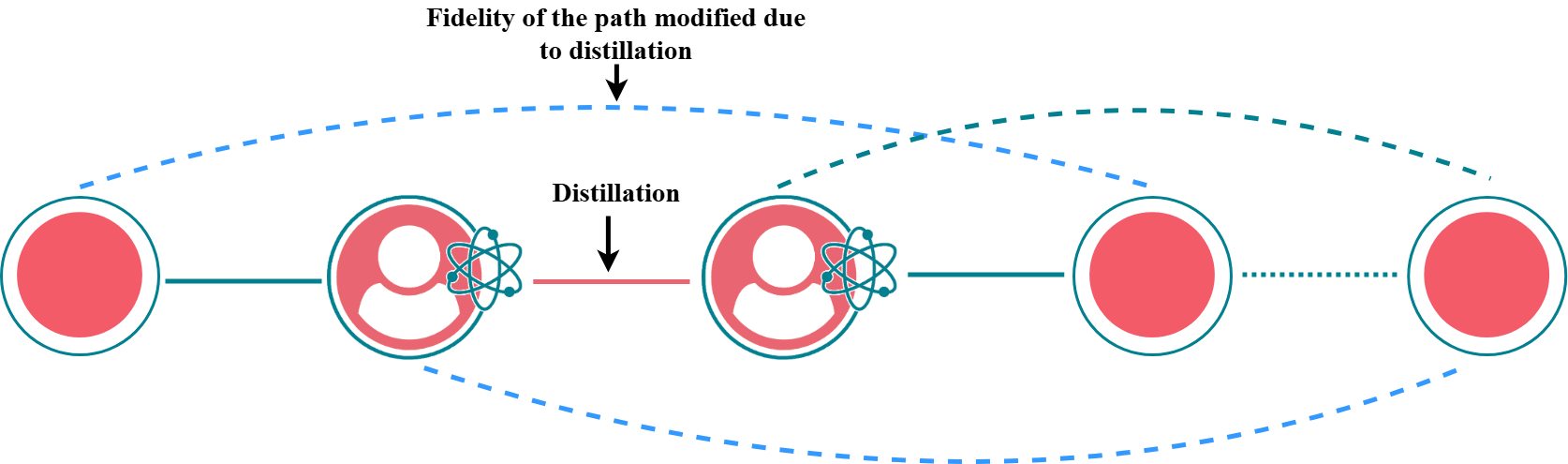}
	\hfill
	\includegraphics[width=0.47\textwidth]{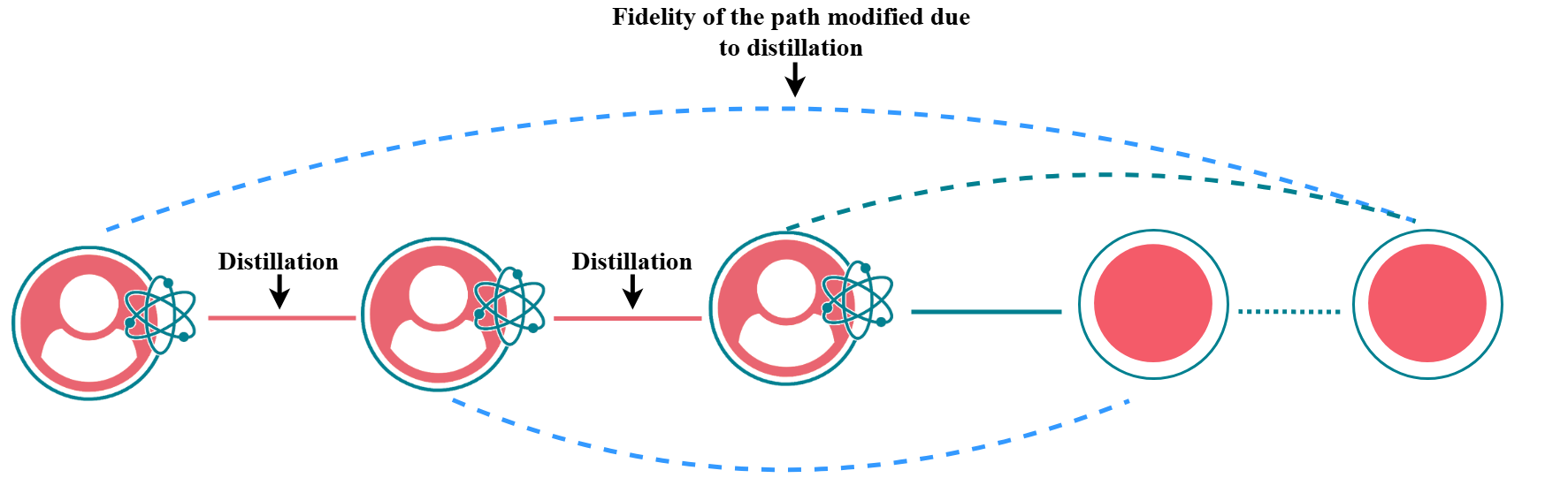}
	
	\parbox{0.47\textwidth}{\centering (a) Restricted-User Distillation Model (RUDM)}
	\hfill
	\parbox{0.47\textwidth}{\centering (b) Open-User Distillation Model (OUDM)}\\
	
	\caption{Two proposed models for position-dependent entanglement distillation in an LQN.}
	\label{fig:models}
\end{figure*}


\section{Position Dependent Entanglement Distillation in Linear Quantum Repeater Networks}
\label{sec:position_distillation}
\noindent Introducing an ME state into a linear quantum network (LQN) can increase its average teleportation fidelity and, consequently, the network's overall resourcefulness. However, this enhancement depends on the placement of the ME state, making the choice of distillation position crucial. To investigate this positional dependence, we consider two models based on how an ME state influences paths through its corresponding edge. 

\subsection{Restricted-User Distillation Model (RUDM)}
\noindent When we have a resource constraint (in terms of users carrying out distillation), we restrict the distillation between two users in the LQN and call it a restricted-user distillation model (RUDM). In particular, consider the situation where the distillation capability is tied to the infrastructure and agreed users. One pair of adjacent nodes, that is, a single edge $e^D$, has the memories and control needed for distillation. This might be because upgrading one repeater segment is much cheaper than upgrading the whole LQN. Every session that goes through $e^D$ gets to use an ME link at that edge. All other sessions have to use the Werner links. Only the users whose communication passes through the upgraded edge get service. The main design question becomes where to place this edge. Now, we assume that the distillation can take place between nodes $v_i$ and $v_{i+1}$, i.e., at edge $e^D_i=(v_i,v_{i+1})$. After the distillation, the graph is now modified, and we denote it as $\mathcal{L}^{(1)}_Q(N,M)$, where $M$ is the total number of produced ME pairs which can influence paths passing through it, and the subscript $(1)$ stands for the RUDM. A schematic diagram of this model is shown in Fig.~\ref{fig:models}(a). For this model, we calculate the average teleportation fidelity based on the contribution from ME states.\\

\begin{figure}[h]
	\centering
	\includegraphics[width=0.8\linewidth]{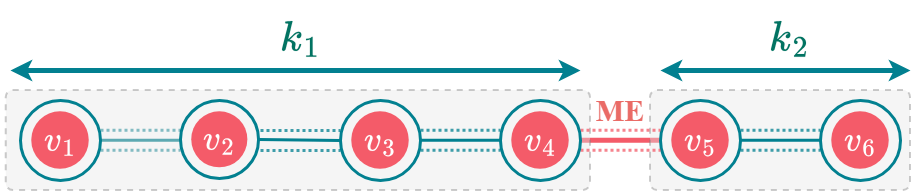}
	\caption{A edge $e^D=(v_4,v_5)$, where distillation can be performed, separates the LQN with $N=6$ into two sub-networks. Here $k_1=4$ and $k_2=2$.}
	\label{fig:LQN_ME}
\end{figure}

\noindent\textbf{Counting Crossing Paths by Werner-Link Length:} We first calculate the number of crossing paths as a function of their Werner link length to evaluate the contribution of various paths to the average teleportation fidelity. In particular, we count the paths that contain a fixed number ($\ell$) of Werner links by taking into account paths that traverse two consecutive blocks of size ($k_1$) and ($k_2$) as shown in Fig.~\ref{fig:LQN_ME}.
Let us consider edge $e^D$ as the distillation position on the LQN. This edge partitions the LQN of $N = k_1 + k_2$ nodes into two blocks: a block of $k_1$ nodes, consisting of $k_1 - 1$ Werner links on its left, and a block of $k_2$ nodes, consisting of $k_2 - 1$ Werner links on its right (See Fig.~\ref{fig:LQN_ME}). 
%
Let $i$ and $j$ denote the numbers of Werner links traversed by a path in the $k_1$ and $k_2$ blocks, respectively. Their ranges are given by
\begin{equation}
	i \in \{0, 1, \ldots, k_1 - 1\}\,, \quad j \in \{0, 1, \ldots, k_2 - 1\}\,.
	\label{eq:ij_range}
\end{equation}
In that case, the total number of Werner links crossed by the path is $\ell = i + j$
with $0 \leq i \leq k_1 - 1$, and $0 \leq j \leq k_2 - 1$. By substituting $j$, we have
\begin{equation}
	0 \;\leq\; \ell - i \;\leq\; k_2 - 1 \implies i \leq \ell\,, \quad i \geq \ell - (k_2 - 1)\,.
	\label{eq:bounds_i}
\end{equation}
Collecting all the constraints on $i$, we obtain the lower bounds $i \geq 0$ and $i \geq \ell - (k_2 - 1)$, and the upper bounds $i \leq \ell$ and $i \leq k_1 - 1$. Combining these constraints yields the effective range
\begin{equation}
	\max\big(0,\; \ell - (k_2 - 1)\big) \;\leq\; i \;\leq\; \min\big(k_1 - 1,\; \ell\big)\,.
	\label{eq:effective_bounds}
\end{equation}
The number of integers in this range gives the number of crossing paths with a fixed Werner length $\ell$, and it is given by
\begin{equation}
	C_\ell = \min\big(k_1 - 1,\, \ell\big) - \max\big(0,\, \ell - (k_2 - 1)\big) + 1\,.
	\label{eq:Cell}
\end{equation}
To ensure nonnegative values of the path count for values of $\ell$ outside the admissible range, we define $\widetilde{C}_\ell = \max(0,C_\ell).$
Furthermore, summing $\widetilde{C}_\ell$ over all admissible Werner-link lengths gives the total number of paths crossing the edge $e^D$, which is
\begin{equation}
	\sum_{\ell=0}^{N-2}\widetilde{C}_\ell = k_1k_2.
	\label{eq:Cell_sum}
\end{equation}
This value is also the total number of ME links that can be placed on the crossing paths to enhance $\Ftel$.\\

\noindent\textbf{Calculation of Average Teleportation Fidelity:} 
\noindent We now compute the $\Ftel$ of the LQN. If the path consists of Werner links with uniform visibility factors, then the teleportation fidelity is given by $\mathcal{F}_{\ell} = \frac{1}{2}(1+p^{\ell})$ after $k-1$ intermediate swaps, and a path consisting of the ME link alone contributes $\mathcal{F}_0 = 1$. Moreover, there are a total of $\binom{N}{2}$ source-target pairs possible in the case of a $\widetilde{\mathcal{L}}_Q(N,M)$, and we can split the pairs into two separate parts.\\
When the paths between $v_S$ and $v_T$ do not cross the ME link, it implies that both nodes lie in the same block. A block of $k_1$ nodes contains $k_1 - \ell$ pairs at Werner distance $\ell$, so the two blocks contribute $\mathcal{F}^{(k_1)} = \sum_{\ell=1}^{k_1 - 1} (k_1 - \ell) \mathcal{F}_{\ell}$ and $\mathcal{F}^{(k_2)} = \sum_{\ell=1}^{k_2 - 1} (k_2 - \ell)  \mathcal{F}_{\ell}$
\label{eq:no_crossing}
respectively to the $\Ftel$. Next, we consider the ($v_S,v_T$) pairs for which the crossing can occur. Now, using the counting function of Eq.~\eqref{eq:Cell}, we have $\mathcal{F}^{(k_1 k_2)} = \sum_{\ell=0}^{k_1 + k_2 - 2} \widetilde{C}_\ell \mathcal{F}_{\ell}$. Finally, combining the contributions, the average teleportation fidelity for the fixed position of the ME link is
\begin{eqnarray}
    F_{\mathrm{avg}}^{\mathrm{tel}} = \frac{2}{N(N-1)}\lrtb{\mathcal{F}^{(k_1)}+\mathcal{F}^{(k_2)}+\mathcal{F}^{(k_1k_2)}}.
    \label{eq:Favg}
\end{eqnarray}
The optimal position of the ME link is obtained by maximizing Eq.~\eqref{eq:Favg} over all partitions $(k_1, k_2)$ with $k_1 + k_2$ fixed.
\begin{tcolorbox}[breakable,colback=gray!8!white,colframe=gray!40!black]
\noindent\textbf{An Example:} As an illustration, we consider $\mathcal{L}_Q(6)$ where the distillation is performed on $e_4=(v_4,v_5)$. Therefore, it turns to $\widetilde{\mathcal{L}}_Q(6,8)$ as $k_1 = 4$ and $k_2 = 2$ as shown in Fig.~\ref{fig:LQN_ME}. For the non-crossing pairs in the $k_1$ block,
\begin{equation}
	\mathcal{F}^{(k_1)} = \sum_{\ell=1}^{3} (4 - \ell)\mathcal{F}_{\ell} = 3\mathcal{F}_1 + 2\mathcal{F}_{2} + \mathcal{F}_3. \nonumber
\end{equation}
On the other hand, the contribution from the $k_2$ block is
\begin{equation}
	\mathcal{F}^{(k_2)} = \sum_{\ell=1}^{2} (2 - \ell)\mathcal{F}_{\ell} = \mathcal{F}_1. \nonumber
\end{equation}
For the crossing pairs, we evaluate $C_\ell$ from Eq.~\eqref{eq:Cell} as follows:
\begin{align}
	\ell = 0:&\quad \widetilde{C}_0 = \max\lrtb{0,\min(3,0) - \max(0,-1) + 1} = 1\,, \nonumber\\
	\ell = 1:&\quad \widetilde{C}_1 = \max\lrtb{0,\min(3,1) - \max(0,0) + 1} = 2\,, \nonumber\\
	\ell = 2:&\quad \widetilde{C}_2 = \max\lrtb{0,\min(3,2) - \max(0,1) + 1} = 2\,, \nonumber\\
	\ell = 3:&\quad \widetilde{C}_3 = \max\lrtb{0,\min(3,3) - \max(0,2) + 1} = 2\,, \nonumber\\
	\ell = 4:&\quad \widetilde{C}_4 = \max\lrtb{0,\min(3,4) - \max(0,3) + 1} = 1\,. \nonumber
\end{align}
Therefore, the contribution from crossing $k_1$ to $k_2$ is
\begin{align}
	\mathcal{F}^{(k_1 k_2)} = \sum_{\ell=0}^{4} \widetilde{C}_\ell \mathcal{F}_{\ell}
	=& \mathcal{F}_0 + 2\mathcal{F}_1 + 2\mathcal{F}_2 + 2\mathcal{F}_3 + \mathcal{F}_4. \nonumber
	\label{eq:crossing_example}
\end{align}
The total number of crossing pairs is $k_1k_2=8$. Together with the $7$ non-crossing pairs, these account for all $\binom{6}{2}=15$ source-target pairs in the LQN, as expected. Finally, the average teleportation fidelity of the LQN from Eq.~\eqref{eq:Favg} is given by
\begin{eqnarray*}
    \Ftel = \frac{1}{15}\lrtb{\mathcal{F}_0 + 6\mathcal{F}_1 + 4\mathcal{F}_2 + 3\mathcal{F}_3 + \mathcal{F}_4}.
\end{eqnarray*}
Therefore, for $\widetilde{\mathcal{L}}_Q(6,8)$ and $p=0.7$, $\Ftel \approx 0.7809$.
\end{tcolorbox}

\subsection{Open-User Distillation Model (OUDM)}
\noindent Now, we consider distillation as a service that all users can use. Any two nearby nodes can run distillation, and when a session asks for it, an ME link is created on the spot, no matter where the source and target are. As the distillation takes time, the states corresponding to the links lose their fidelity while a session is waiting \cite{Ferreira2024}. Therefore, each session is allowed to use one distillation. A schematic diagram is shown in Fig.~\ref{fig:models}(b). The main design question now is which sessions should get the ME links. Similarly, we calculate the average teleportation fidelity for this model. Here, we denote the LQN after ME-state placement by $\mathcal{L}^{(2)}_Q(N,M)$, where $M$ represents the total number of produced ME pairs that can influence paths passing through the corresponding edges. The superscript (2) identifies the OUDM.\\

\noindent\textbf{Calculation of Average Teleportation Fidelity:} The average teleportation fidelity of $\mathcal{L}_Q(N)$ is given in Eq.~\eqref{eq:ftel_chain}. Suppose that we distill an ME link at edge $e^D$. Consequently, the contribution of the path of length $l_r$, i.e., $\mathcal{F}_{l_r}$, is replaced by $\mathcal{F}_{l_r-1}$, where $1\leq l_r\leq E$. Thus, the average teleportation fidelity becomes
\begin{eqnarray} 
	\Ftel(N,1,p) = \frac{2}{N(N-1)} \left[\sum_{j=1}^{E}(N-j)\mathcal{F}_j - \mathcal{F}_{l_r} + \mathcal{F}_{{l_r}-1}\right].
\end{eqnarray}
Here, $\mathcal{F}_0=1$. Using $\mathcal{F}_{l_r-1}-\mathcal{F}_{l_r} = \tfrac{1}{2}(1-p)p^{{l_r}-1}$, we obtain
\begin{equation}
	\Ftel(N,1,p) = \Ftel(N,p) + \frac{(1-p)p^{l_r-1}}{N(N-1)}.
    \label{eq:ftel_single_ME}
\end{equation}
Now, let $\mathbb{D}_2$ denote the set of selected distillation locations, with $|\mathbb{D}_2|=M$, and let $\mathcal{P}(\mathbb{D}_2)$ denote the corresponding collection of paths selected for distillation under OUDM. The $M$ ME links are used to enhance $M$ distinct source--destination pairs, whose corresponding path lengths are $l_1,l_2,\ldots,l_M$. Since there are $N-l$ source-target pairs connected by paths of length $l$, at most $N-l$ of the path lengths $l_r$ can equal $l$. Each selected path contributes $\mathcal{F}_{l_r-1}$ instead of $\mathcal{F}_{l_r}$. Therefore,
\begin{align}
	\Ftel(N,M,p) &= \frac{2}{N(N-1)} \left[ \sum_{j=1}^{E}(N-j)\mathcal{F}_j
	+ \sum_{r=1}^{M} \left( \mathcal{F}_{l_r-1} - \mathcal{F}_{l_r} \right) \right] \nonumber\\
	&= \Ftel(N,p) + \frac{1-p}{N(N-1)} \sum_{r=1}^{M} p^{l_r-1}.
	\label{eq:ftel_multi_ME}
\end{align}
Eq.~\eqref{eq:ftel_multi_ME} holds for any placement in which the $M$ ME states assist $M$ distinct sessions.
\begin{figure}[h]
	\centering
	\includegraphics[width=0.8\linewidth]{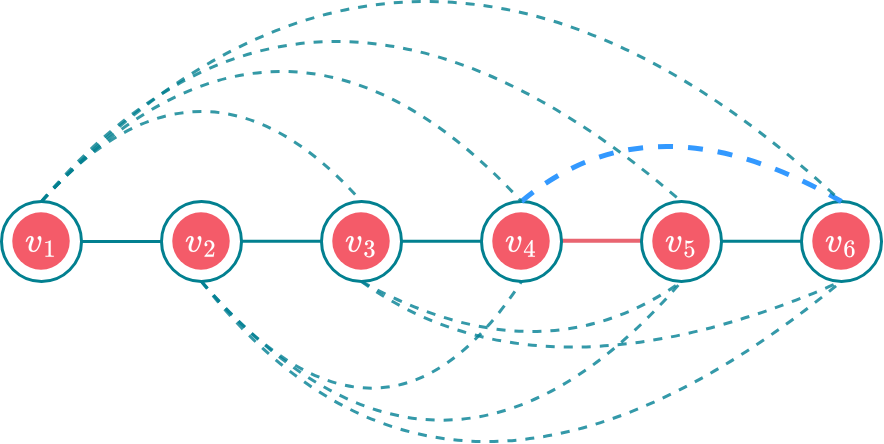}
	\caption{Entanglement distillation is performed between $v_4$ and $v_5$, yielding one ME link, which is then assigned to the path connecting $v_4$ and $v_6$. Consequently, the contribution of this length-$l_2$ path changes from $\mathcal{F}_2$ to $\mathcal{F}_1$.}
	\label{fig:LQN_ME_M2}
\end{figure}
\begin{tcolorbox}[breakable,colback=gray!8!white,colframe=gray!40!black]
\noindent\textbf{An Example:} As an illustration, we choose $\mathcal{L}_Q(6)$. For this LQN, the average teleportation fidelity is given by
\begin{eqnarray*}
	\Ftel(6,p) = \frac{1}{15}\lrtb{5\mathcal{F}_1+4\mathcal{F}_2+3\mathcal{F}_3+2\mathcal{F}_4+\mathcal{F}_5}.
\end{eqnarray*}
Now, if we place an ME on the path connecting $v_4$ and $v_6$ as shown in Fig.~\ref{fig:LQN_ME_M2}, then $\Ftel$ of $\mathcal{L}_Q^{(2)}(6,1)$ is given by
\begin{eqnarray*}
	\Ftel(6,1,p) = \frac{1}{15}[6\mathcal{F}_1+3\mathcal{F}_2+3\mathcal{F}_3+2\mathcal{F}_4+\mathcal{F}_5].
\end{eqnarray*}
For $p=0.7$, the initial $\Ftel(6,0.7) \approx 0.7379$, whereas the final $\Ftel(6,1,0.7) \approx 0.7449$.
\end{tcolorbox}

\section{Optimize the Distillation Location in Linear Quantum Repeater Networks}
\label{sec:optimized_distillation}
\noindent In this section, we determine the optimal distillation locations under both RUDM and OUDM to maximize the average teleportation fidelity of the LQN. Finally, we compare the optimized performance of the two models.

\subsection{Optimization of the Distillation Location for RUDM}
\noindent We begin with RUDM and show how to optimize the distillation location of the ME state so that $\Ftel$ is maximized. The following theorem describes the optimal location of distillation for a $\mathcal{L}^{(1)}_Q(N,M)$ in terms of maximizing the average teleportation fidelity.
\begin{theorem}
	The average teleportation fidelity $\Ftel$ of $\mathcal{L}^{(1)}_Q(N,M)$ attains its maximum when the distillation can be done at the center, i.e., edge $e^D$ is placed in the middle of the LQN. When $N$ is even, there is one best edge, $e^D_{N/2}$, and it cuts the LQN into two equal blocks. When $N$ is odd, the two middle edges $e^D_{\lfloor N/2\rfloor}$ and $e^D_{\lceil N/2\rceil}$ work as well as each other because of symmetry, and the blocks differ by one node in size. Mathematically, the average teleportation fidelity $\Ftel$ of $\mathcal{L}^{(1)}_Q(N,M)$ attains its maximum iff 
	\begin{eqnarray}
		\abs{k_1 - k_2} \leq 1 \implies k_1 \in \{\lfloor{N/2\rfloor},\lceil{N/2\rceil}\}
		\label{eq: thm1}
	\end{eqnarray}
    where $k_1$ and $k_2 = N-k_1$ are the sizes of two blocks separated by the edge $e^D$ on the LQN where the distillation occurs and $0\leq M \leq k_1k_2$.
    \label{thm1}
\end{theorem}
\begin{proof}
	The distilled edge $e^D$ leaves the $\mathcal{F}_{ST}$ of every source-target pair inside a single block unchanged. Let us consider that $\mathbb{D}_1$ is the set of source-target pairs for which the crossing occurs and it satisfies $\abs{\mathbb{D}_1}=k_1k_2$. Now, consider the crossing pairs $(v_S,v_T) \in \mathbb{D}_1$ which use $i$ Werner links in the $k_1$ block and $j$ in the $k_2$ block. For this type of block, the initial fidelity is $\mathcal{F}_{ST}^{i+j+1}$ as it uses $i+j+1$ Werner links. After the distillation, the fidelity of the same pair is $\mathcal{F}_{ST}^{i+j}$. Therefore, for the pair $(v_S,v_T)$, the change in the fidelity is $\mathcal{F}_{ST}^{i+j}-\mathcal{F}_{ST}^{i+j+1} = \frac{1}{2}(1-p)p^{i+j}$. For all such pairs, we have to sum over $0\le i \le k_1-1$ and $0\le j \le k_2-1$, the difference
    \begin{eqnarray}
        \Delta(k_1) &=& \Ftel(N,M,p)-\Ftel(N,p) = \frac{1-p}{N(N-1)} \sum_{i=0}^{k_1-1}p^i\sum_{j=0}^{k_2-1}p^j \nonumber\\
        &=& \frac{(1-p^{k_1})(1-p^{k_2})}{N(N-1)(1-p)} \nonumber\\
        &=& \frac{1+p^N-(p^{k_1}+p^{N-k_1})}{N(N-1)(1-p)},
        \label{eq:gain_m1}
    \end{eqnarray}
    where $k_2=N-k_1$ and $0<p<1$. Now, maximizing $\Delta(k_1)$ is equivalent to minimizing $f(k_1)=(p^{k_1}+p^{N-k_1})$ over $k\in\{1,\hdots,N-1\}$. Now,
    \begin{eqnarray}
        f(k_1+1) - f(k_1) = (1-p)(p^{N-k-1}-p^k).
    \end{eqnarray}
    This difference is negative for $k_1<\frac{N-1}{2}$, zero for $k_1=\frac{N-1}{2}$, and positive for $k_1>\frac{N-1}{2}$ for $0<p<1$. Therefore, for a fixed value of $k_1$, $f(k_1)$ is strictly decreasing and then strictly increasing. Now,
    \begin{itemize}
        \item For $N=2n$, the minimum is at $k_1=n=\frac{N}{2}$ and $k_2 = k_1$.
        \item For $N=2n+1$, the minimum is attained exactly at $k=n$ and $k=n+1$, which implies $\abs{k_1-k_2}=1$.
    \end{itemize}
    Combining these results, we have $\abs{k_1-k_2} \leq 1$, i.e., $k_1 \in \{\lfloor N/2 \rfloor,\lceil N/2 \rceil\}$. Every other $k_1$ gives a strictly larger $f(k_1)$, hence a strictly smaller $\Ftel$.
\end{proof}
%
\begin{tcolorbox}[breakable,colback=gray!8!white,colframe=gray!40!black]
\noindent\textbf{An Example:} Let us consider $\mathcal{L}^{(1)}_Q(6,M)$. According to Theorem~\ref{thm1}, $\Ftel$ is maximum when $k_1=3$ and $0\leq M \leq 9$. Whereas for $\mathcal{L}^{(1)}_Q(7,M)$, $\Ftel$ is maximum when $k_1=\lfloor{7/2}\rfloor = 3$ or $k_1=\lceil{7/2}\rceil = 4$ with $0\leq M \leq 12$.
\end{tcolorbox}

\subsection{Optimization of the Distillation Location for OUDM}
\noindent Now, we consider OUDM and similarly show the related theorem and the proof to optimize the position for the corresponding case.
\begin{theorem}
    Consider the OUDM with $1\le M\le\binom{N}{2}$ ME states obtained by distillation, where each session receives at most one ME state. The average teleportation fidelity is maximized by assigning the ME states to the shortest paths first, followed by paths of successively increasing length. Mathematically, let $L$ be the length of the
    longest path that receives an ME state, i.e., the smallest integer satisfying $\sum_{l=1}^{L}(N-l)\ge M$, and write
    \begin{equation}
    M=\sum_{l=1}^{L-1}(N-l)+m_L,\qquad 1\le m_L\le N-L .
    \label{eq:thm21}
    \end{equation}
    Then, in the optimal assignment, all $N-l$ sessions of every length $l<L$ receive an ME state, $m_L$ sessions of length $L$ receive one, and no session longer than $L$ receives one.
    \label{thm2}
    \end{theorem}
\begin{proof}
	\textbf{Single ME State:} We begin with how much a single ME state improves $\Ftel$. Consider a session for the node pair $(v_S,v_T)$ whose path has length $l$, i.e., it consists of $l$ Werner links. If this session receives an ME state, the path now has $l-1$ Werner links. In that case, the $\mathcal{F}^{ST}$ will change to
    \begin{eqnarray}
        \mathcal{F}^{ST}_{l-1} - \mathcal{F}^{ST}_l = \frac{1}{2}(p^{l-1}-p^l) = \frac{1}{2}(1-p)p^{l-1}.
    \end{eqnarray}
    As $\Ftel$ is the average over all $\binom{N}{2}$ sessions, this ME state increases $\Ftel$ by
    \begin{eqnarray}
        \Delta_l = \frac{1-p}{N(N-1)}p^{l-1}.
    \end{eqnarray}
    As each session receives at most one ME state, this increase does not depend on where the other ME states are placed.\\
    
    \noindent \textbf{Multiple ME State:} For $M$ number of ME states, the total increase in $\Ftel$ is therefore simply the sum of $\Delta_l$ over the $M$ sessions that receive an ME state. To make this sum maximum or optimized, we should distribute the ME states to the sessions with the largest values of $\Delta_l$. Since $0\leq p\leq 1$, the factor
	$p^{l-1}$ becomes smaller as $l$ grows, so
	\begin{eqnarray}
		\Delta_1\geq \Delta_2\geq\dots\geq \Delta_{N-1}.
	\end{eqnarray}
    Hence, a session with a shorter path always gains more from an ME state than a session with a longer path. Therefore, the optimal choice is to give the ME states first to the shortest paths and then
	to paths of successively increasing length.\\

    \noindent\textbf{Placing the ME states:} Now, we count how far the $M$ ME states reach. There are $N-l$ sessions of length $l$, so there are $\sum_{l=1}^{L}(N-l)$ sessions of length $1,2,\dots,L$ in total. By the definition of $L$, this number is at least $M$, while the number of sessions of length $1,2,\dots,L-1$ is smaller than $M$. Hence the ME states are enough to cover all $N-l$ sessions of every length $l<L$, and the remaining
    \begin{equation}
    m_L=M-\sum_{l=1}^{L-1}(N-l)
    \end{equation}
    ME states go to sessions of length $L$, with $1\le m_L\le N-L$. No ME states are left for paths longer than $L$.
\end{proof}
\begin{figure*}
    \centering
    \includegraphics[width=0.33\textwidth]{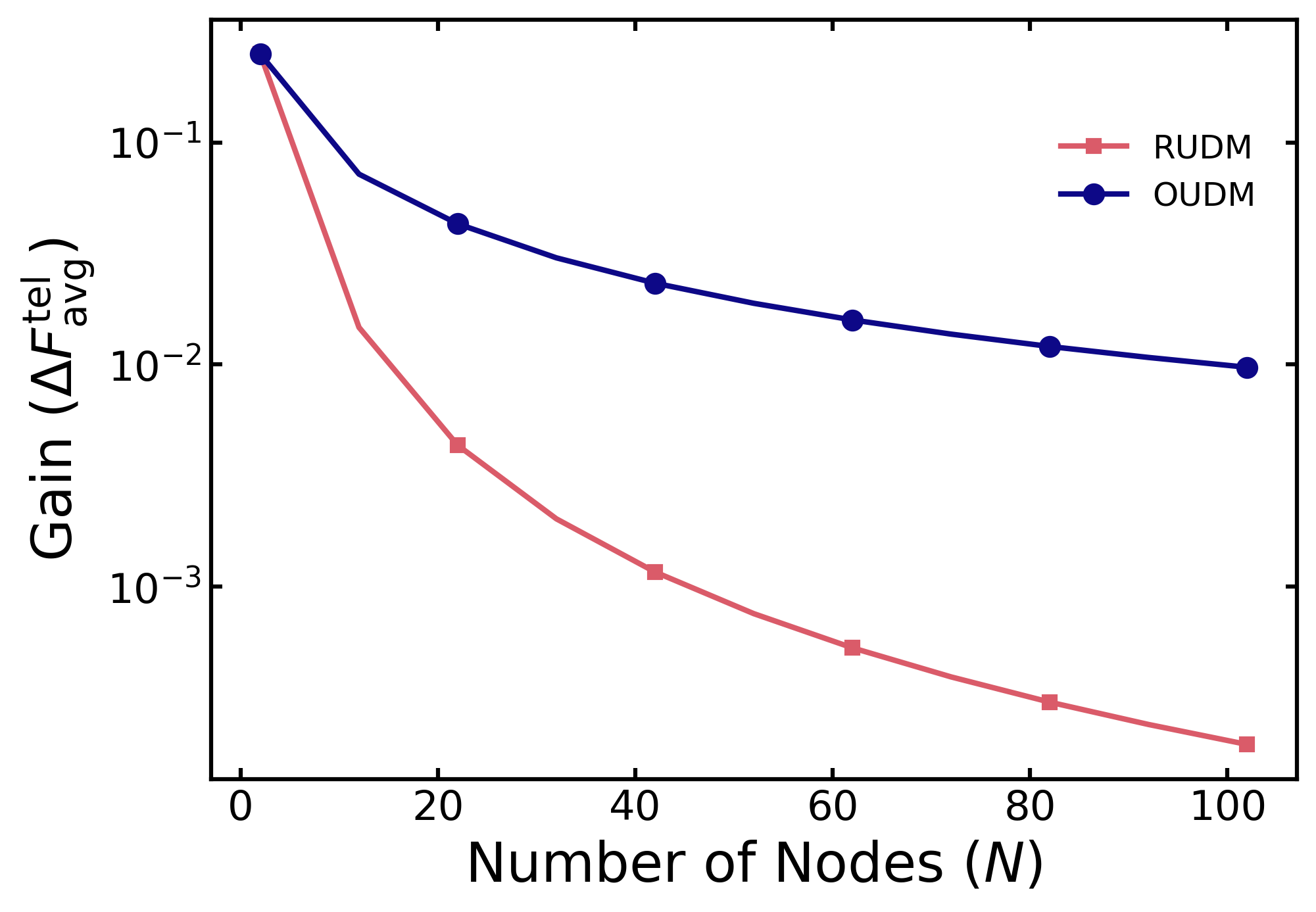}
    \hfill
    \includegraphics[width=0.33\textwidth]{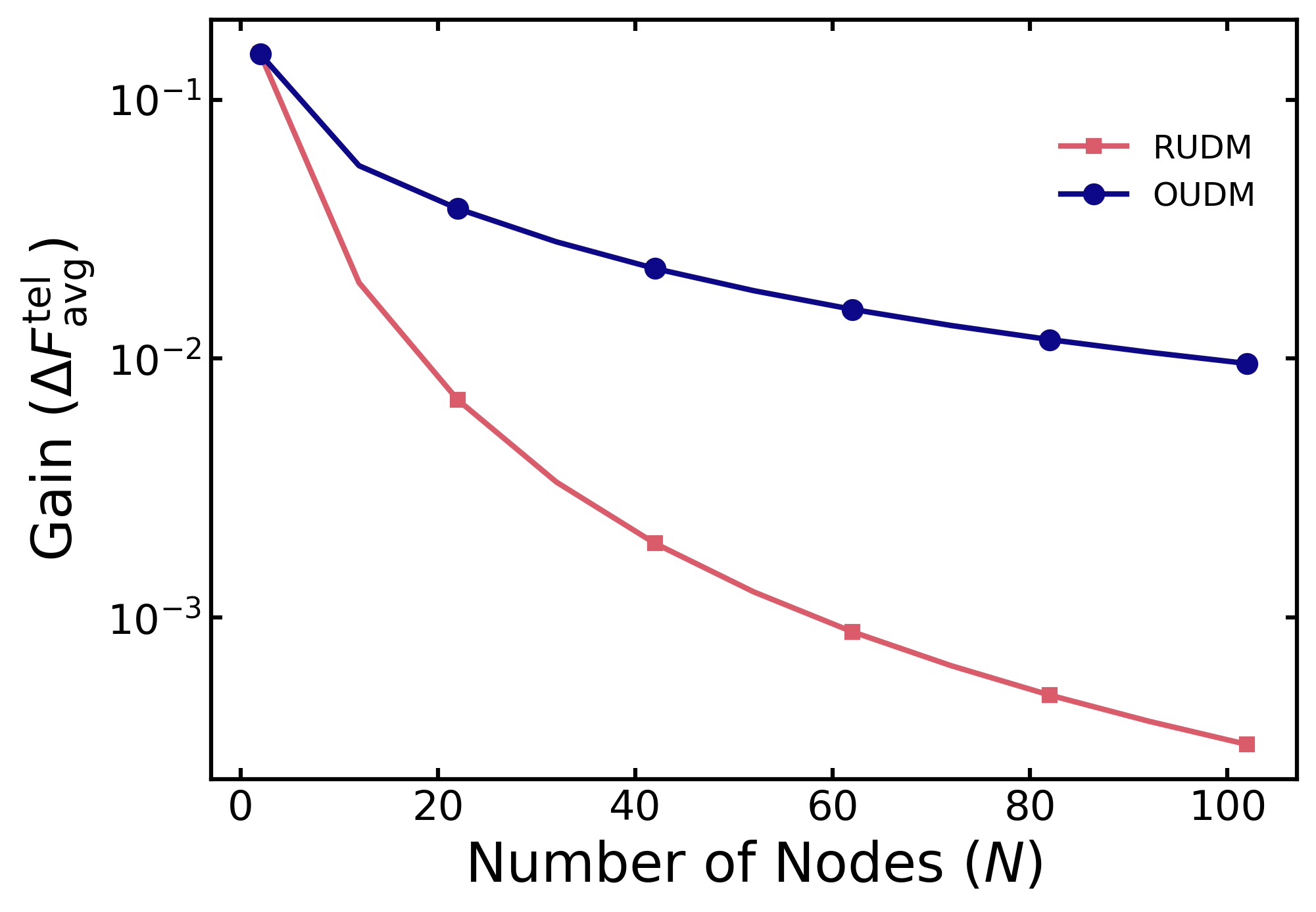}
    \hfill
    \includegraphics[width=0.33\textwidth]{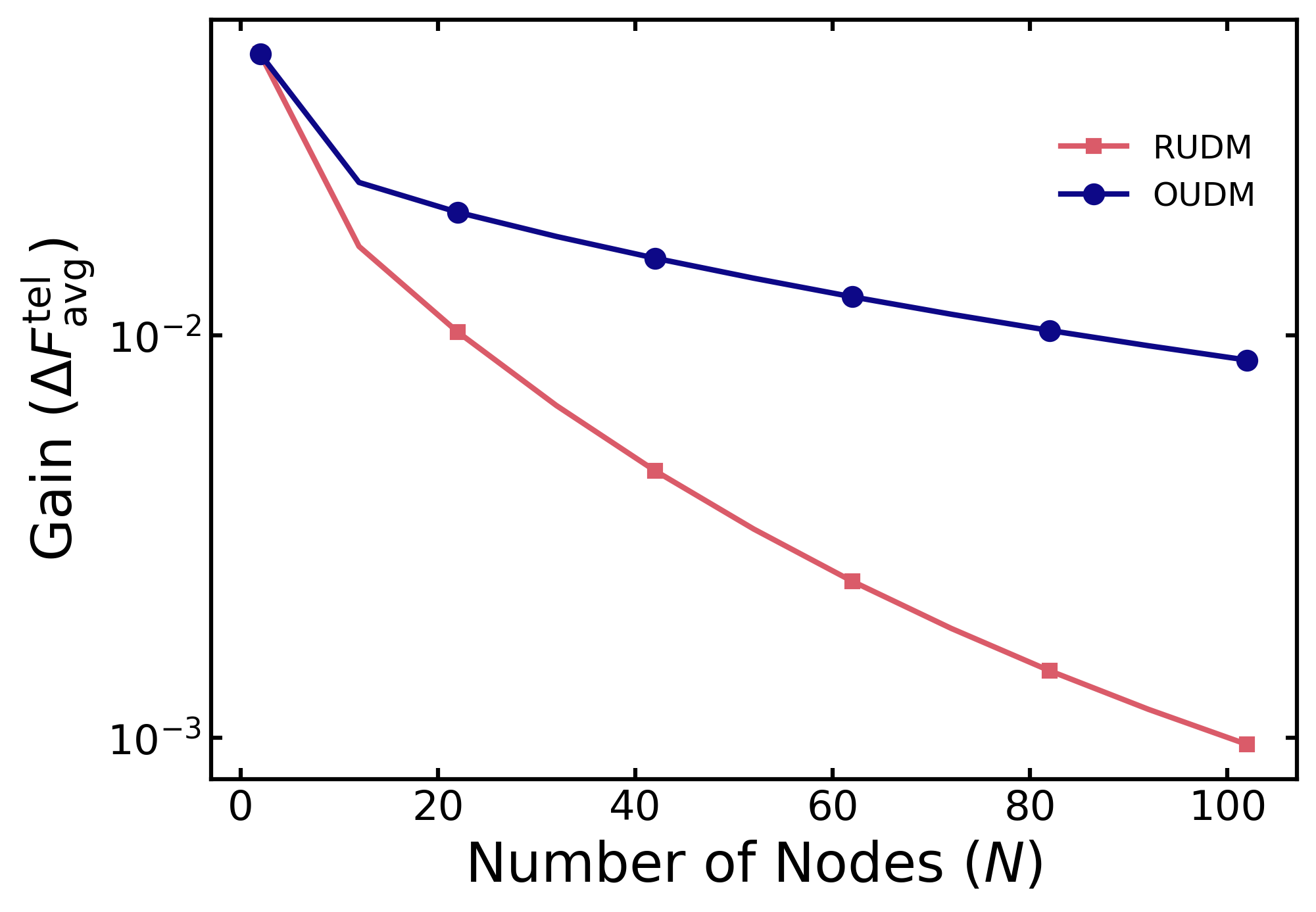}

    \parbox{0.33\textwidth}{\centering (a) $p=0.5$}
    \hfill
    \parbox{0.33\textwidth}{\centering (b) $p=0.7$}
    \hfill
    \parbox{0.33\textwidth}{\centering (c) $p=0.9$}
    \caption{The variation of gain of $\Ftel$ $(\Delta\Ftel)$ for both models with respect to the total network size for different values of $p$. The gains are equal only for $N=2$. For larger $N$ values, the gain decreases as the total network size increases.} 
    \label{fig:gain}
\end{figure*}

\begin{tcolorbox}[breakable,colback=gray!8!white,colframe=gray!40!black]
\noindent\textbf{An Example:} Let us consider $\mathcal{L}^{(2)}_Q(5,6)$. The ten sessions of this network have the following path lengths:
\begin{itemize}
\item Session of $l_1$: $(v_1,v_2)$, $(v_2,v_3)$, $(v_3,v_4)$, $(v_4,v_5)$;
\item Session of $l_2$: $(v_1,v_3)$, $(v_2,v_4)$, $(v_3,v_5)$;
\item Session of $l_3$: $(v_1,v_4)$, $(v_2,v_5)$;
\item Session of $l_4$: $(v_1,v_5)$.
\end{itemize}
The four sessions of length one can take only four of the six ME states, so the remaining two go to sessions of length two. Hence $L=2$ and, according to Theorem~\ref{thm2},
\begin{equation*}
M=\underbrace{4}_{\sum_{l<L}(N-l)}+\underbrace{2}_{m_L}, \qquad 1\le m_L=2\le N-L=3 ,
\end{equation*}
Therefore, the optimal allocation is that four ME states go to sessions of length one, two to sessions of
length two, and none to longer sessions. Counting the fidelity of every session, the optimal average teleportation fidelity is
\begin{eqnarray*}
\Ftel(5,6,0.7)&=&\frac{1}{10}\lrtb{4\mathcal{F}_0+2\mathcal{F}_1+\mathcal{F}_2+2\mathcal{F}_3+\mathcal{F}_4}\nonumber\\
&\approx& 0.8408 .
\end{eqnarray*}
Without distillation, the same network has $\Ftel\approx 0.7598$.
\end{tcolorbox}

\subsection{A Bridge between RUDM and OUDM}
\noindent Let us establish a connection between RUDM and OUDM. To this end, we begin with RUDM and consider the network $\mathcal{L}_Q^{(1)}(N,k_1k_2)$. Our objective is to achieve the same average teleportation fidelity $\Ftel$ under both models.\\
To establish this correspondence, we first determine the optimal distillation position according to RUDM. Based on this position, we identify $k_1$ and $k_2$ and calculate the corresponding path-counting distribution $\widetilde{C}_\ell$. We then place ME states on paths of length $l=\ell+1$, following the distribution $\widetilde{C}_\ell$, until the network $\mathcal{L}_Q^{(1)}(N,k_1k_2)$ is obtained. Finally, we evaluate the average teleportation fidelity using the expression derived for OUDM. Thus, after placing all $k_1k_2$ ME states, we obtain Eq.~\eqref{eq:m2m1_1}.
%
    \begin{eqnarray}
    \Ftel(N,k_1k_2,p) &&= \Ftel(N,p) + \frac{1-p}{N(N-1)} \sum_{r=1}^{k_1k_2} p^{l_r-1} \nonumber\\
    &&= \Ftel(N,p) + \frac{1-p}{N(N-1)} \nonumber\\
    &&[\underbrace{p^{l_1-1}}_{\widetilde{C}_0}+\underbrace{p^{l_2-1}+\hdots+p^{l_2-1}}_{\widetilde{C}_1}+\hdots+\nonumber\\&&\underbrace{p^{l_{k_1k_2}-1}+\hdots +p^{l_{k_1k_2}-1}}_{\widetilde{C}_{_{N-2}}}] \nonumber\\
    &&= \Ftel(N,p) + \frac{1-p}{N(N-1)}\sum_{l=1}^{N-1} x_l^{(1)}p^{l-1}.\nonumber\\
    \label{eq:m2m1_1}
\end{eqnarray}
%
This is how we can obtain the RUDM from OUDM by sequentially distilling MEs at appropriate positions. However, we place the ME according to Theorem ~\ref{thm2}; the average teleportation fidelity is maximized by placing the ME states on the shortest-length paths. In particular, multiple ME states should be distilled consecutively to paths in increasing order of their length, starting from the shortest paths. Therefore, in this case,
%
    \begin{eqnarray}
    \Ftel(N,k_1k_2,p) &&= \Ftel(N,p) + \frac{1-p}{N(N-1)} \sum_{r=1}^{k_1k_2} p^{l_r-1} \nonumber\\&&
    = \Ftel(N,p) + \frac{1-p}{N(N-1)} [\underbrace{p^{l_1-1}+\hdots+p^{l_1-1}}_{N-1}+\nonumber\\&&\underbrace{p^{l_2-1}+\hdots+p^{l_2-1}}_{N-2}+\hdots+\nonumber\\&&\text{up to $k_1k_2$ MEs}]\nonumber\\
    &&= \Ftel(N,p) + \frac{1-p}{N(N-1)}\sum_{l=1}^{N-1} x_l^{(2)}p^{l-1}.\nonumber\\    
    \label{eq:m2m1_2}
\end{eqnarray}
%
The relative gain, the comparison, and the optimal way of distillation is mentioned in the following theorem.
\begin{theorem}
For the same number $k_1k_2$ of ME links, the maximum average teleportation fidelity achievable under OUDM is greater than or equal to that achievable under RUDM, i.e.,
\begin{eqnarray}
    \Ftel(N,k_1k_2,p)|^{(2)} \geq \Ftel(N,k_1k_2,p)|^{(1)}. 
\end{eqnarray}
Equality holds for $N=2$ (equivalently, $k_1k_2=1$) and for $p=1$.
\label{thm3}
\end{theorem}
\begin{proof}
From Eq.~\eqref{eq:m2m1_1} and Eq.~\eqref{eq:m2m1_2}, we can write the gain as
\begin{eqnarray*}
\Delta^{(1)} &=& \frac{1-p}{N(N-1)}\sum_{l=1}^{N-1} x_l^{(1)}p^{l-1},\\
\label{eq:gain1}
\Delta^{(2)} &=& \frac{1-p}{N(N-1)}\sum_{l=1}^{N-2} x_l^{(2)}p^{l-1},
\label{eq:gain2}
\end{eqnarray*}  
Here, in the case of both models (where $i=\{1,2\}$ suggests RUDM and OUDM, respectively)
\begin{equation}
	\sum_{l=1}^{N-1}x_l^{(i)}=k_1k_2,\qquad 0\leq x_l^{(i)}\leq N-l .
	\label{eq:thm3_constraint}
\end{equation}
For RUDM, the ME states are placed on the crossing paths, so $x_l^{(1)}=\widetilde{C}_{l-1}$. Since the crossing paths of length $l$ are some of the $N-l$ paths of length $l$, we have $\widetilde{C}_{l-1}\le N-l$, and RUDM therefore satisfies Eq.~\eqref{eq:thm3_constraint}. In other words, the RUDM placement is one of the possible placements in OUDM. Finally, $\Delta^{(2)}$ is the largest value among all placements satisfying
Eq.~\eqref{eq:thm3_constraint} according to Theorem \ref{thm2}. Therefore,
\begin{equation}
	\Delta^{(2)}\ge\Delta^{(1)} .
\end{equation}
Equality holds for $N=2$ (equivalently, $k_1k_2=1$), where both models place the single ME state on the only path, and trivially for $p=1$, where $\Delta^{(1)}=\Delta^{(2)} = 0$.
\end{proof}
\begin{tcolorbox}[breakable,colback=gray!8!white,colframe=gray!40!black]
\noindent\textbf{An example:} Consider $\mathcal{L}_Q(4)$ with $M=4$ ME states. In RUDM, distillation is performed at the central edge $e_2=(v_2,v_3)$, which splits the chain into two blocks of $k_1=k_2=2$ nodes. The $k_1k_2=4$ sessions crossing $e_2$ each receive one ME state: the session $(v_2,v_3)$ of length one, the sessions
$(v_1,v_3)$ and $(v_2,v_4)$ of length two, and the session $(v_1,v_4)$ of length three. In OUDM, the same four ME states are assigned according to Theorem~\ref{thm2}: three to the sessions of length one and one to a session of length two. Since each ME state reduces the length of its path by one, the gains in the average teleportation fidelity are
\begin{eqnarray*}
\Delta^{(1)}&=&\frac{1}{6}\Big[(\mathcal{F}_0-\mathcal{F}_1)
+2(\mathcal{F}_1-\mathcal{F}_2)+(\mathcal{F}_2-\mathcal{F}_3)\Big],\\
\Delta^{(2)}&=&\frac{1}{6}\Big[3(\mathcal{F}_0-\mathcal{F}_1)
+(\mathcal{F}_1-\mathcal{F}_2)\Big],
\end{eqnarray*}
where the subscripts $(1)$ and $(2)$ refer to RUDM and OUDM, respectively. Their difference is
\begin{eqnarray*}
\Delta^{(2)}-\Delta^{(1)}
&=&\frac{1}{6}\left[2\mathcal{F}_0-3\mathcal{F}_1+\mathcal{F}_3\right] \nonumber\\
&=& \frac{1}{12}\,(1-p)^2(2+p)\;\geq\;0
\end{eqnarray*}
for all $p\in[0,1]$, with equality only for $p=1$. Hence, OUDM outperforms RUDM for the same number of ME states, in agreement with Theorem~\ref{thm3}.
\end{tcolorbox}
\noindent To see how the advantage of OUDM scales with the network size, we compare the gain $\Delta \Ftel$ of the two models with the same number $M=k_1k_2$ of ME links, with RUDM at its optimal edge following Theorem~\ref{thm1} and OUDM following Theorem~\ref{thm2}. For RUDM, the gain is given by Eq.~\eqref{eq:gain_m1}, and for OUDM it is the sum of the $k_1k_2$ largest terms in Eq.\eqref{eq:ftel_multi_ME}. As shown in Fig.~\ref{fig:gain}, for different values of $p$, the two models coincide only for $N=2$. Beyond that, the gap grows with $N$. This is because most of the $k_1k_2$ crossing paths in RUDM are long, so an ME link on them contributes only a small factor $p^{l-1}$, whereas OUDM places its ME links on the shortest paths.

\section{Distillation Cost Analysis in a Linear Quantum Network}
\label{sec:distillation_cost}
\noindent In this section, we analyze the distillation cost associated with the proposed models and evaluate the resources required to achieve quantum advantage. To quantify this cost, we use the yield defined in Eq.~\eqref{eq:yield}. Accordingly, generating one ME link requires $1/Y$ Werner states. This quantity serves as the basis for evaluating the distillation cost under the proposed models.\\

\noindent\textbf{Distillation Cost for RUDM:} For the distilled edge $e^D$, the maximum requirement is $k_1k_2$ ME links. Therefore, the corresponding distillation cost is
\begin{eqnarray}
    C[\mathcal{L}_Q^{(1)}(N, k_1k_2)]=\frac{k_1k_2}{Y} \text{ Werner pairs}.
\end{eqnarray}
If the distillation supplies $m\leq k_1k_2$ ME links, the cost is $C[\mathcal{L}_Q^{(1)}(N, m)]=\frac{m}{Y}$ pairs, and we can assign them in increasing pathlength order to optimize the $\Ftel$.\\

\noindent\textbf{Distillation Cost for OUDM}
In this model, each ME link is distilled on one edge of its assigned path of length $l_r$ and each of the $M$ placements requires one ME link:
\begin{eqnarray}
     C[\mathcal{L}_Q^{(2)}(N, M)]=\frac{M}{Y}.
\end{eqnarray}
Hence, at $M=k_1k_2$ both models have equal cost. Since the $M$ ME links are assigned to distinct source-target pairs, $M\leq \binom{N}{2}$, and therefore
\begin{eqnarray}
    0\le C[\mathcal{L}^{(2)}_Q(N, M)]\le\frac{N(N-1)}{2Y}.
\end{eqnarray}
At the upper bound, every path of length $l$ is reduced to $l-1$ Werner links.\\

\begin{figure*}
    \centering
    \includegraphics[width=0.33\textwidth]{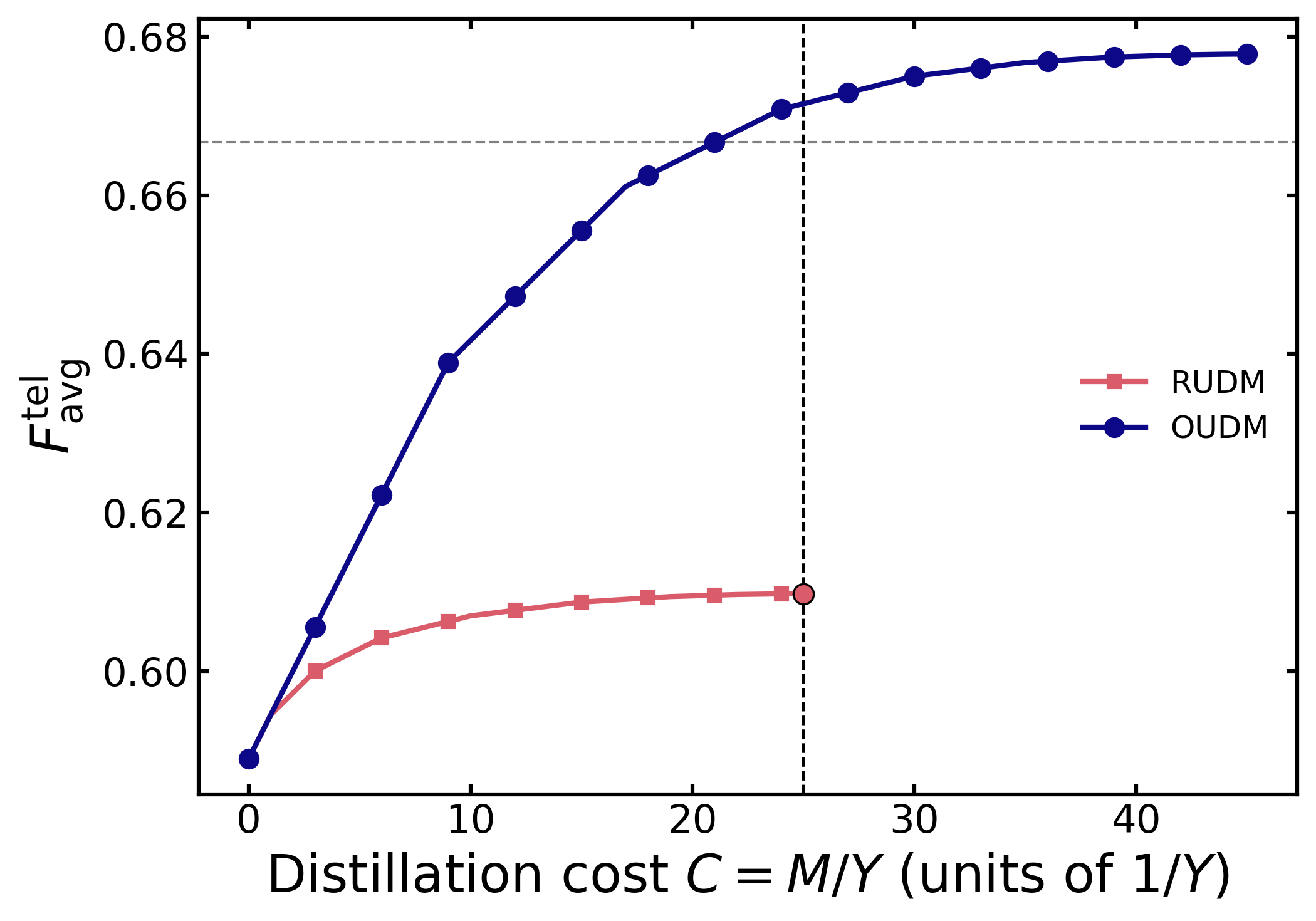}
    \hfill
    \includegraphics[width=0.33\textwidth]{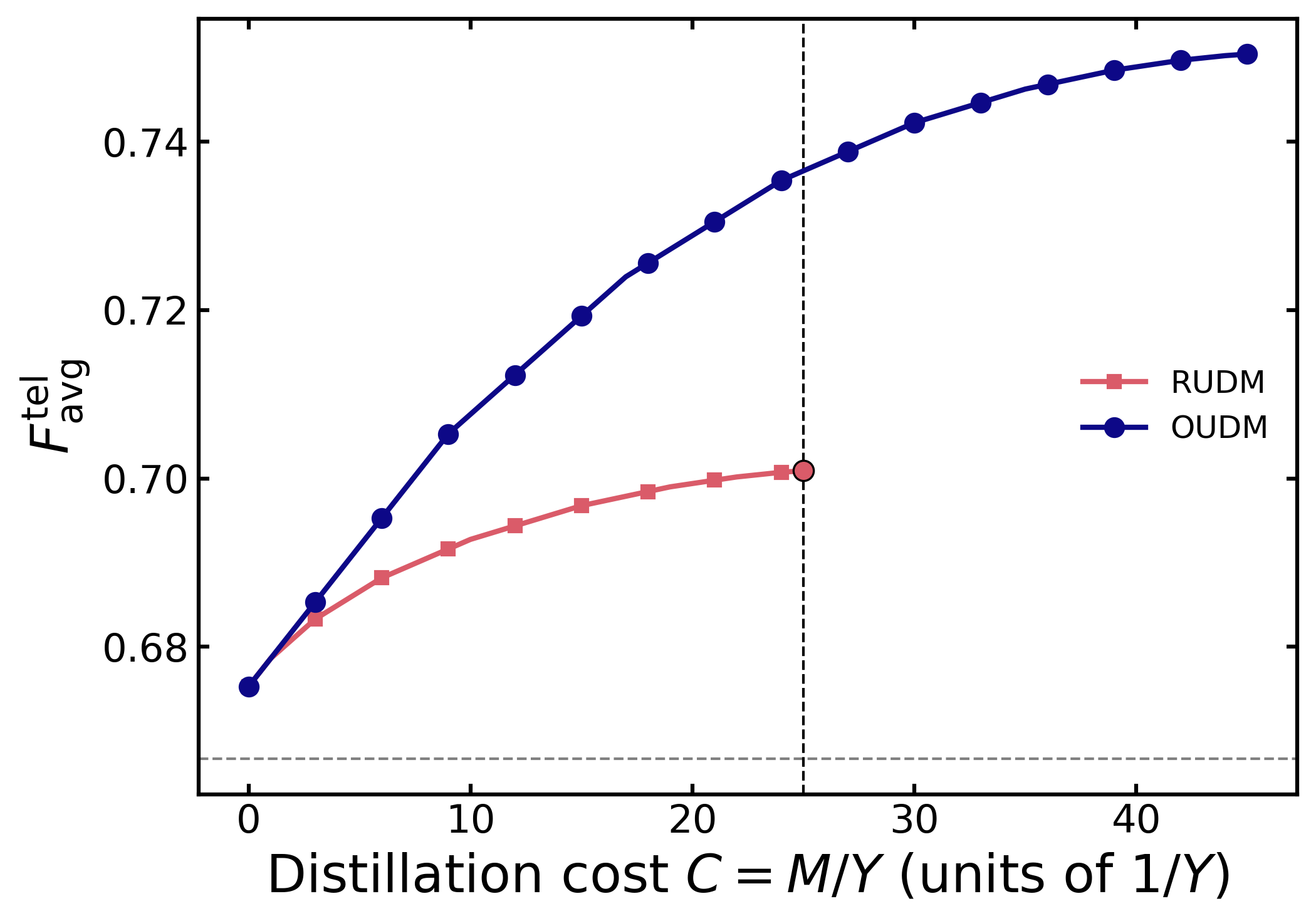}
    \hfill
    \includegraphics[width=0.33\textwidth]{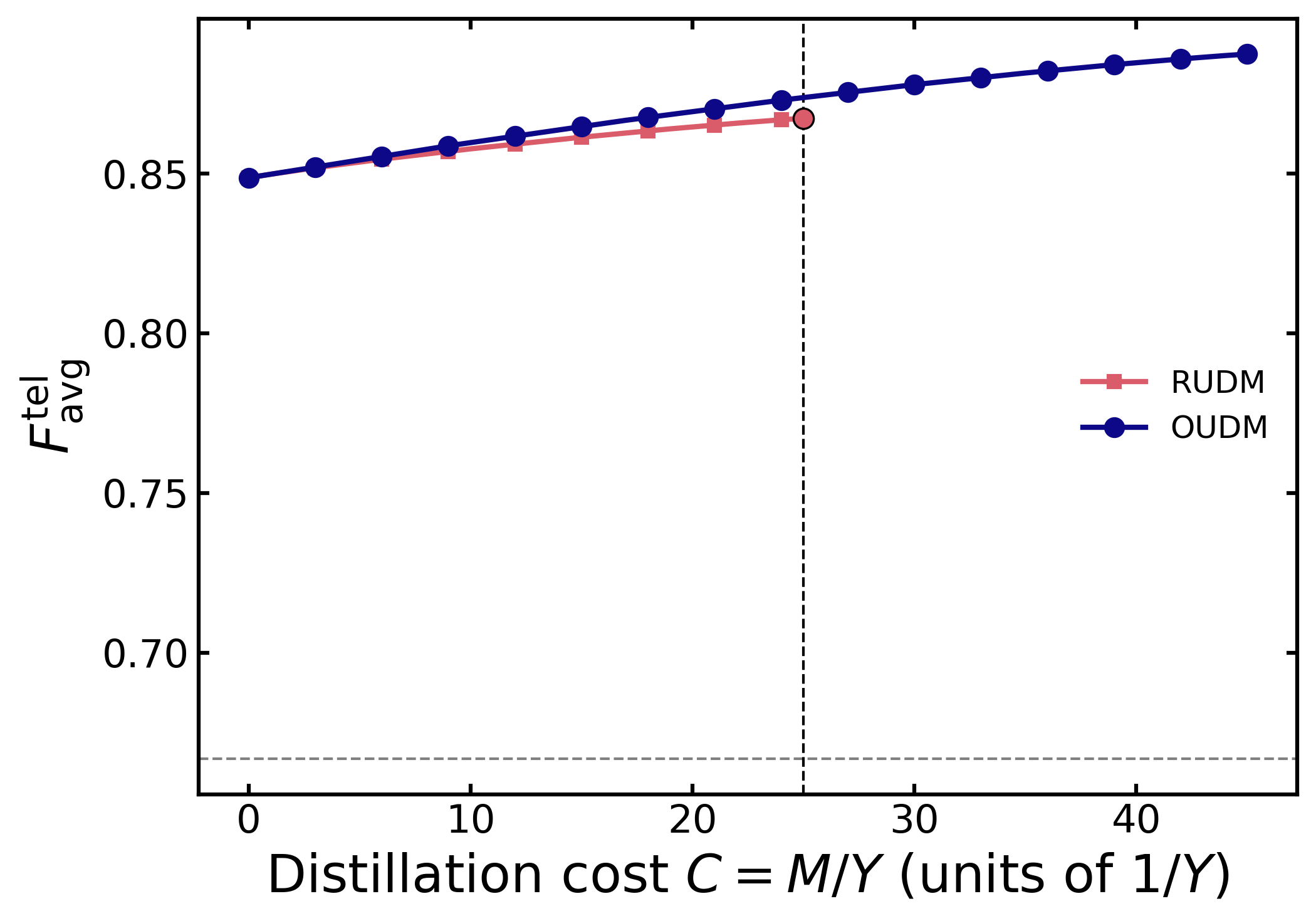}

    \parbox{0.33\textwidth}{\centering (a) $p=0.5$}
    \hfill
    \parbox{0.33\textwidth}{\centering (b) $p=0.7$}
    \hfill
    \parbox{0.33\textwidth}{\centering (c) $p=0.9$}
    \caption{The plot of $\Ftel$ for both models as a function of distillation cost for $\mathcal{L}_Q(10)$, for (a) $p=0.5$, (b) $p=0.7$ and (c) $p=0.9$. The horizontal line suggests $\Ftel=\frac{2}{3}$.} 
    \label{fig:cost1}
\end{figure*}

\noindent\textbf{Comparison of the Distillation Costs:} Fig.~\ref{fig:cost1} shows $\Ftel$ of LQN as a function of the distillation cost $C=M/Y$ for $N=10$ and $p=0.7$. Both curves start from the undistilled value $\Ftel(10,0.7)\approx0.675$. Let us first consider the distillation in RUDM. Here all links are distilled on the single edge $e^D$. For the optimized case according to Theorem~\ref{thm1}, $k_1k_2 = 25$ is the maximum number of MEs that can be placed in this case, and to extend RUDM beyond that, the distillation on a second edge is required. On the other hand, OUDM can assign an ME link to any $(v_s,v_T)$ pair and therefore can continue up to $M=45$. At every cost, OUDM yields a higher $\Ftel$ than RUDM, in agreement with Theorem~\ref{thm3}.\\

\begin{figure*}
    \centering
    \includegraphics[width=0.33\textwidth]{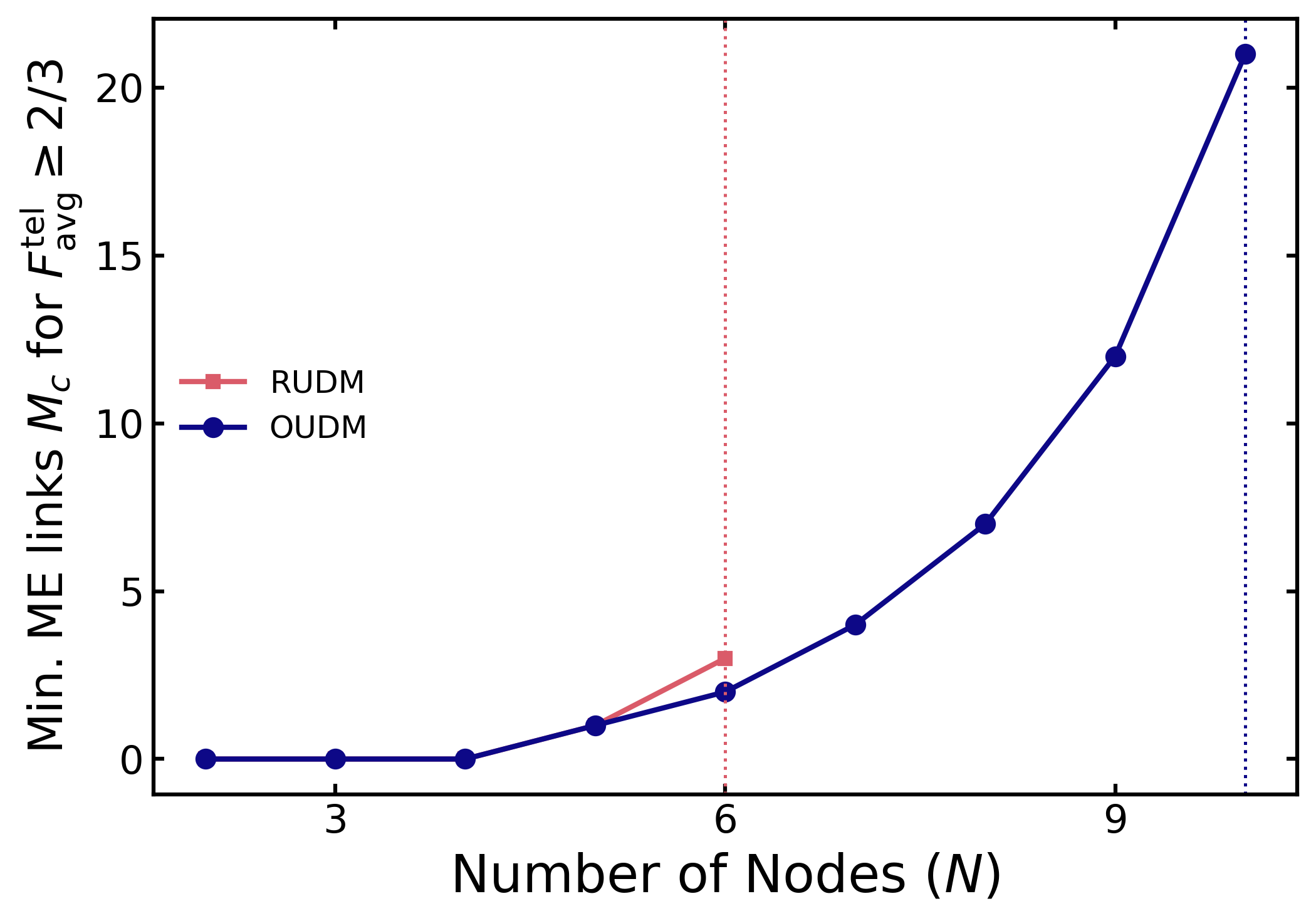}
    \hfill
    \includegraphics[width=0.33\textwidth]{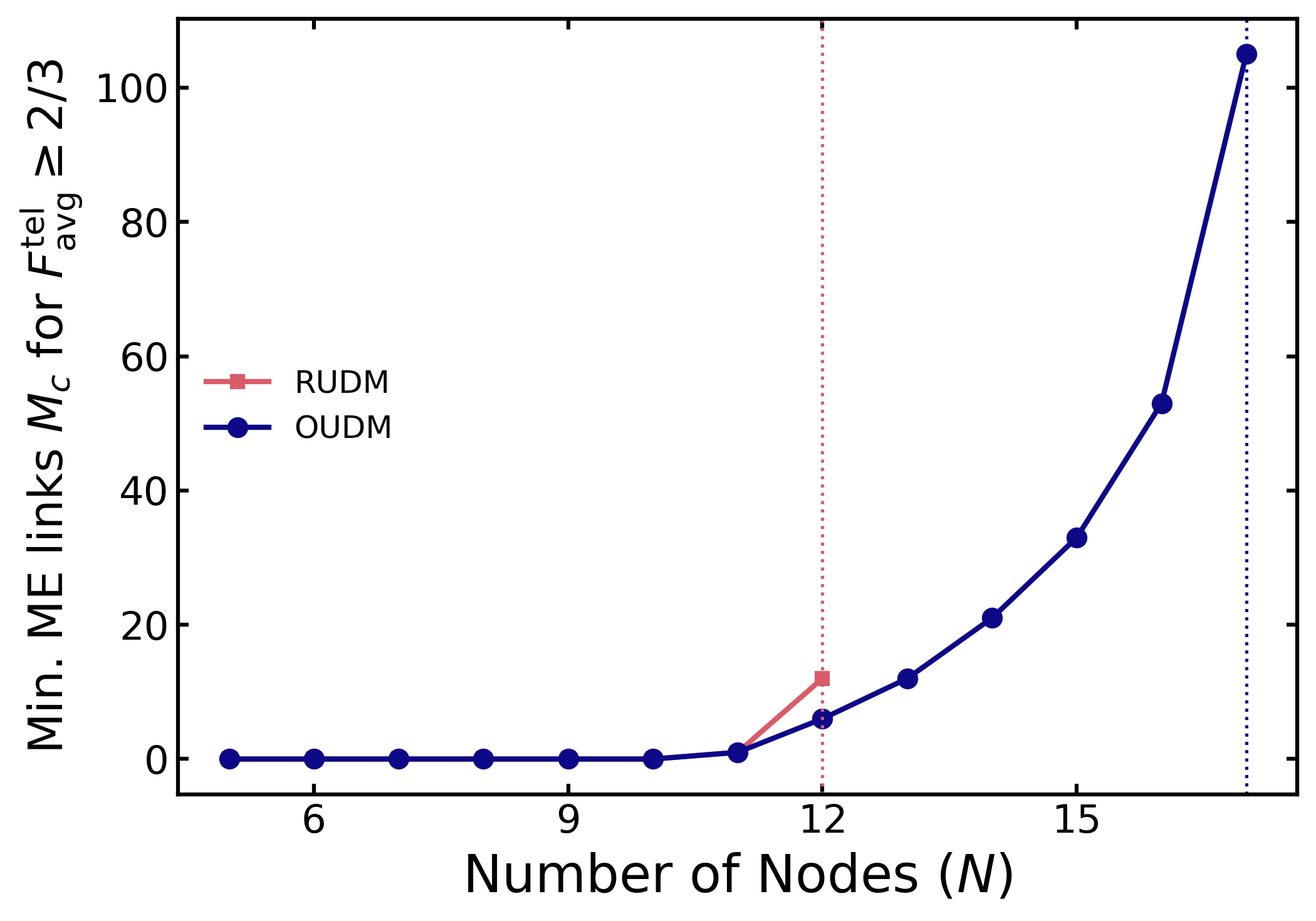}
    \hfill
    \includegraphics[width=0.33\textwidth]{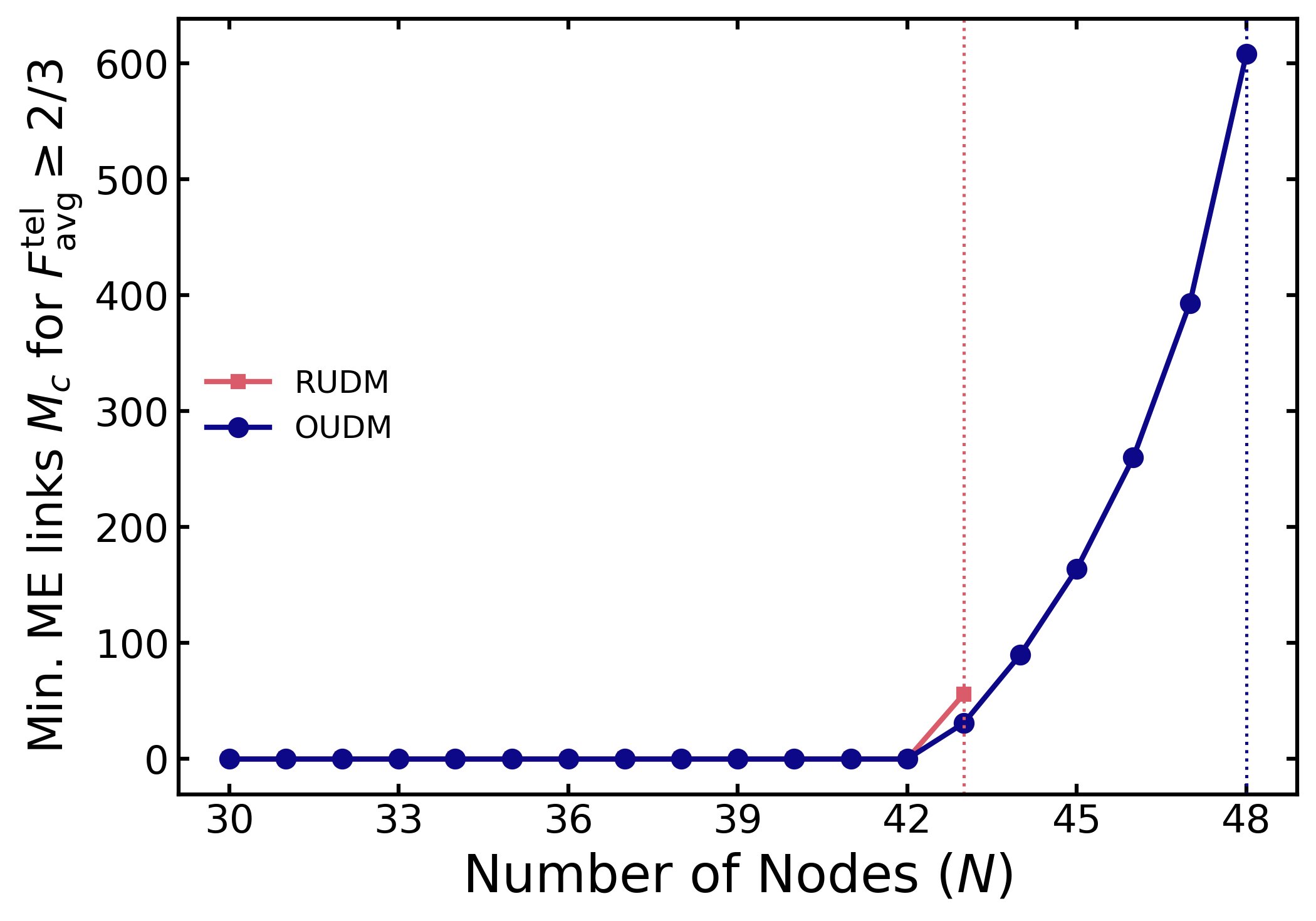}

    \parbox{0.33\textwidth}{\centering (a) $p=0.5$}
    \hfill
    \parbox{0.33\textwidth}{\centering (b) $p=0.7$}
    \hfill
    \parbox{0.33\textwidth}{\centering (c) $p=0.9$}
    \caption{Minimum number of ME links $M_c$ (cost $M_c/Y$) required by
    OUDM and RUDM to achieve $F^{\rm tel}_{\rm avg}\geq\frac{2}{3}$ as a
    function of $N$, for (a) $p=0.5$, (b) $p=0.7$ and (c) $p=0.9$.  The
    vertical lines mark the largest $N$ for which each model can reach
    $F^{\rm tel}_{\rm avg}=\frac{2}{3}$.} 
    \label{fig:cost2}
\end{figure*}

\noindent\textbf{Minimum Distillation Costs to Achieve the Quantum Advantage:}  Fig.~\ref{fig:cost2} shows the minimum number of ME links $M_c$, i.e. the minimum distillation cost $M_c/Y$, required for
$\Ftel\geq 2/3$ as a function of $N$. For small networks no distillation is needed, since the undistilled network already satisfies $\Ftel\geq 2/3$. Beyond this point, $M_c$ grows rapidly with $N$, because each additional node adds long paths with small fidelity while each ME link contributes at most $(1-p)/N(N-1)$ to $\Ftel$. Whenever both models can reach the classical limit, OUDM requires
fewer ME links than RUDM, as mentioned in Theorem~\ref{thm3}. For instance, at $N=12$ and $p=0.7$, OUDM needs $M_c=6$, whereas RUDM needs $M_c=12$; at $N=43$ and $p=0.9$, the values are $31$ and $56$. Moreover, both models also have a maximum network size, marked by the vertical
lines in Fig.~\ref{fig:cost2}, beyond which $\Ftel\geq 2/3$ cannot be reached. For RUDM, this happens because the distilled edge can supply at most $k_1k_2$ ME links, so the gain is bounded by Eq.~\eqref{eq:gain_m1}. OUDM is limited by the fact that each source--target pair receives at most one ME link, so even with all $N(N-1)/2$ links, every path is only shortened by one Werner link. Its limit is $N=10$, $17$ and $48$, where it requires $21$ of $45$, $105$ of $136$ and $608$ of $1128$ available ME links, respectively.

%

\section{Teleportation Fidelity of Node Subsets in a Linear Quantum Network}
\label{sec:subsets}

\noindent Up to now, we have optimized the distillation location with respect to $\Ftel$, where every source-target pair of the LQN is given equal weight. However, in a practical network, all the nodes need not take part in the communication simultaneously. A few nodes may act as active users, while the remaining nodes only work as repeaters. In that case, the quantity of interest is the teleportation fidelity among the communicating nodes. In this section, we evaluate this quantity for RUDM and OUDM.

\subsection{Average Teleportation Fidelity of a Subset of Nodes}

\noindent Let us consider a subset $\mathcal{A}\subseteq\mathbb{V}$ of $s\geq2$ nodes of $\mathcal{L}_Q(N)$. The average teleportation fidelity of this subset is defined as
\begin{equation}
	F^{\rm tel}_{\mathcal{A}}=\binom{s}{2}^{-1}\sum_{\substack{S<T\\ v_S,v_T\in\mathcal{A}}}\mathcal{F}_{\ell_{ST}},
	\label{eq:subset_fidelity}
\end{equation}
where $\ell_{ST}$ is the number of Werner links on the path between $v_S$ and $v_T$ after distillation. Before distillation, $\ell_{ST}=T-S$. If the path is influenced by an ME link, i.e., it contains the distilled edge in RUDM or it is one of the selected paths in OUDM, then $\ell_{ST}=T-S-1$. For $\mathcal{A}=\mathbb{V}$, Eq.~\eqref{eq:subset_fidelity} reduces to $\Ftel$.\\
Each source-target pair appears in $\binom{N-2}{s-2}$ subsets of size $s$, and this number does not depend on the pair. Therefore, averaging $F^{\rm tel}_{\mathcal{A}}$ over all the $\binom{N}{s}$ subsets of size $s$ gives back $\Ftel$, and from Theorem~\ref{thm3}, OUDM gives the larger value on average for every $s$. However, the fidelity of an individual subset can be much lower than this average. To see this, we recall from Eq.~\eqref{eq:ftel_single_ME} that an ME link placed on a path with $\ell$ Werner links increases the fidelity of that path by
\begin{equation}
	\mathcal{F}_{\ell-1}-\mathcal{F}_{\ell}=\tfrac{1}{2}(1-p)\,p^{\ell-1}.
	\label{eq:gain}
\end{equation}
Since this increment is maximum at $\ell=1$, OUDM assigns the ME links to the shortest paths first (Theorem~\ref{thm2}) and reaches the longest paths only at the end. On the other hand, in RUDM the distilled edge influences every path passing through it, including the longest one.

\begin{tcolorbox}[breakable,colback=gray!8!white,colframe=gray!40!black]
\noindent\textbf{An Example:} Let us consider $\mathcal{L}_Q(5)$ with $p=0.7$. In this case, a path contains at most four Werner links, and the corresponding fidelities are $\mathcal{F}_0=1$, $\mathcal{F}_1=0.85$, $\mathcal{F}_2=0.745$, $\mathcal{F}_3=0.6715$ and $\mathcal{F}_4=0.62005$. We compare $\mathcal{L}_Q^{(1)}(5,6)$ and $\mathcal{L}_Q^{(2)}(5,6)$ following Theorem~\ref{thm3}. For RUDM, the distillation is performed on $e_2=(v_2,v_3)$, which gives $k_1=2$ and $k_2=3$, and the six pairs $(v_S,v_T)$ with $S\leq2<T$ are influenced. For OUDM, following Theorem~\ref{thm2}, four ME links are assigned to the paths of length one and the remaining two to $(v_1,v_3)$ and $(v_2,v_4)$. The values of $\ell_{ST}$ and $\mathcal{F}_{\ell_{ST}}$ for all the pairs are listed below, where the influenced paths are shown in bold.
\begin{center}
	\renewcommand{\arraystretch}{1.1}\setlength{\tabcolsep}{4pt}
	\begin{tabular}{cc|cc|cc}
	\hline\hline
	 & & \multicolumn{2}{c|}{RUDM} & \multicolumn{2}{c}{OUDM}\\
	$(v_S,v_T)$ & $T-S$ & $\ell_{ST}$ & $\mathcal{F}_{\ell_{ST}}$ & $\ell_{ST}$ & $\mathcal{F}_{\ell_{ST}}$\\
	\hline
	$(v_1,v_2)$ & 1 & 1 & 0.85 & \textbf{0} & \textbf{1}\\
	$(v_2,v_3)$ & 1 & \textbf{0} & \textbf{1} & \textbf{0} & \textbf{1}\\
	$(v_3,v_4)$ & 1 & 1 & 0.85 & \textbf{0} & \textbf{1}\\
	$(v_4,v_5)$ & 1 & 1 & 0.85 & \textbf{0} & \textbf{1}\\
	\hline
	$(v_1,v_3)$ & 2 & \textbf{1} & \textbf{0.85} & \textbf{1} & \textbf{0.85}\\
	$(v_2,v_4)$ & 2 & \textbf{1} & \textbf{0.85} & \textbf{1} & \textbf{0.85}\\
	$(v_3,v_5)$ & 2 & 2 & 0.745 & 2 & 0.745\\
	\hline
	$(v_1,v_4)$ & 3 & \textbf{2} & \textbf{0.745} & 3 & 0.6715\\
	$(v_2,v_5)$ & 3 & \textbf{2} & \textbf{0.745} & 3 & 0.6715\\
	\hline
	$(v_1,v_5)$ & 4 & \textbf{3} & \textbf{0.6715} & 4 & 0.62005\\
	\hline
	\multicolumn{2}{c|}{$\Ftel$} & \multicolumn{2}{c|}{0.81565} & \multicolumn{2}{c}{0.840805}\\
	\hline\hline
	\end{tabular}
\end{center}
In both models, four pairs remain uninfluenced (the entries not in bold). In RUDM, these are the pairs that do not cross $e_2$, namely $(v_1,v_2)$, $(v_3,v_4)$, $(v_4,v_5)$ and $(v_3,v_5)$. In OUDM, these are $(v_3,v_5)$ together with the longest paths $(v_1,v_4)$, $(v_2,v_5)$ and $(v_1,v_5)$, which have the lowest fidelity and, from Eq.~\eqref{eq:gain}, the smallest increment.\\
Without distillation, $\Ftel(5,0.7)=0.759805$, and the difference between the two models is
\begin{eqnarray*}
	&&\Ftel(5,6,p)|^{(2)}-\Ftel(5,6,p)|^{(1)}\nonumber\\
	&&=\frac{1}{20}(1-p)^2(p^2+3p+3)\geq0,
\end{eqnarray*}
which equals $0.025155$ at $p=0.7$.\\
Next, we consider the subsets. For $\mathcal{A}=\{v_1,v_3,v_5\}$, which includes both end nodes, the pairs $(v_1,v_3)$, $(v_3,v_5)$ and $(v_1,v_5)$ have $\ell_{ST}=1,2,3$ in RUDM and $\ell_{ST}=1,2,4$ in OUDM. Using Eq.~\eqref{eq:subset_fidelity}, we obtain
\begin{eqnarray*}
	F^{\rm tel}_{\mathcal{A}}|^{(1)}&=&\tfrac{1}{3}\left(\mathcal{F}_1+\mathcal{F}_2+\mathcal{F}_3\right)=0.7555,\\
	F^{\rm tel}_{\mathcal{A}}|^{(2)}&=&\tfrac{1}{3}\left(\mathcal{F}_1+\mathcal{F}_2+\mathcal{F}_4\right)=0.73835.
\end{eqnarray*}
Therefore, this subset performs better in RUDM, even though $\Ftel$ is larger in OUDM. So, a model that's better on average can be worse for a particular group of users. Repeating the calculation for all the $10$ two-node subsets, i.e., the pairs, the $10$ three-node subsets and the $5$ four-node subsets, we obtain the lowest and highest values of $F^{\rm tel}_{\mathcal{A}}$ for each $s$ as follows:
\begin{center}
	\renewcommand{\arraystretch}{1.1}
	\begin{tabular}{c|cc|cc}
	\hline\hline
	 & \multicolumn{2}{c|}{Lowest} & \multicolumn{2}{c}{Highest}\\
	$s$ & RUDM & OUDM & RUDM & OUDM\\
	\hline
	2 & 0.6715 & 0.62005 & 1 & 1\\
	3 & 0.7555 & 0.73835 & 0.9 & 0.95\\
	4 & 0.78525 & 0.802175 & 0.8575 & 0.89525\\
	\hline\hline
	\end{tabular}
\end{center}
For $s=2$ and $3$, the lowest value is higher in RUDM. In both cases, the subset with the lowest value contains $v_1$ and $v_5$, and the path between them is influenced only in RUDM. For $s=4$, the lowest value is higher in OUDM. The highest value is higher in OUDM for $s=3$ and $4$.\\
Note that the results for $s=3$ and $s=4$ depend on which two of the three paths of length two, $(v_1,v_3)$, $(v_2,v_4)$ and $(v_3,v_5)$, are selected in OUDM, while $\Ftel$ does not, since each of them increases from $\mathcal{F}_2$ to $\mathcal{F}_1$. If we select $(v_1,v_3)$ and $(v_3,v_5)$, the lowest value for $s=3$ becomes $0.76385$, which is higher than that of RUDM. However, the lowest value for $s=4$ then becomes $0.784675$, which is lower than that of RUDM. This is because the subset $\{v_1,v_3,v_5\}$ requires both $(v_1,v_3)$ and $(v_3,v_5)$ to be influenced, while the subset $\{v_1,v_2,v_4,v_5\}$ requires $(v_2,v_4)$, and only two of these three paths can be influenced. Hence, no choice makes the lowest value higher in OUDM for both $s=3$ and $s=4$. On the other hand, the result for $s=2$ does not depend on this choice, as $(v_1,v_5)$ remains uninfluenced in OUDM.
\end{tcolorbox}

\subsection{Teleportation Fidelity of the End-to-End Pair}
\noindent In the above example, the pair $(v_1,v_5)$ has the lowest fidelity in both models, and its fidelity is higher in RUDM. The following theorem shows that this is true for an LQN of any size.
\begin{theorem}
For $N\geq3$ and $0<p<1$, let $k_1k_2$ paths be influenced by ME links in both models, with the ME links of OUDM assigned according to Theorem~\ref{thm2}. Then the lowest teleportation fidelity among all the source-target pairs is $\mathcal{F}_{N-2}$ in RUDM and $\mathcal{F}_{N-1}$ in OUDM.
\label{thm4}
\end{theorem}
\begin{proof}
Since $\mathcal{F}_\ell=\frac{1}{2}(1+p^\ell)$ is strictly decreasing in $\ell$ for $0<p<1$, the pair with the largest $\ell_{ST}$ has the lowest fidelity. Before distillation, $\ell_{ST}=T-S\leq N-1$, and $(v_1,v_N)$ is the only pair with $\ell_{ST}=N-1$.\\
In RUDM, every one of the $k_1k_2$ paths crossing $e^D$ is influenced. Therefore, $\ell_{ST}=T-S-1$ for these paths and $\ell_{ST}=T-S$ for the rest. Since the path between $v_1$ and $v_N$ contains all the edges, it also contains $e^D$, and hence $\ell_{1N}=N-2$. For every other pair, $\ell_{ST}\leq T-S\leq N-2$. Therefore, $\max_{S<T}\ell_{ST}=N-2$, and the lowest fidelity is $\mathcal{F}_{N-2}$.\\
In OUDM, the ME links are assigned to distinct paths in increasing order of length (Theorem~\ref{thm2}). The path between $v_1$ and $v_N$ is the unique longest path, so it receives an ME link only when all the $\binom{N}{2}$ paths do. Now, $k_1+k_2=N$ and $(k_1-k_2)^2\geq0$ imply $k_1k_2\leq N^2/4$, which is smaller than $\binom{N}{2}$ for $N\geq3$. Therefore, $\ell_{1N}=N-1$, whereas $\ell_{ST}\leq N-2$ for every other pair, and the lowest fidelity is $\mathcal{F}_{N-1}$.
\end{proof}
\noindent Theorem~\ref{thm4} leads to the following corollary.
\begingroup
\renewcommand{\thecorollary}{4.1}
\begin{corollary}
For $N\geq3$, under the assumptions of Theorem~\ref{thm4}, every source-target pair shows quantum advantage in RUDM, while the end-to-end pair $(v_1,v_N)$ does not show it in OUDM, if and only if
\begin{equation}
	3^{-1/(N-2)}<p\leq3^{-1/(N-1)}.
	\label{eq:window}
\end{equation}
The range in Eq.~\eqref{eq:window} is non-empty for all $N\geq3$.
\label{cor1}
\end{corollary}
\addtocounter{corollary}{-1}
\endgroup
\begin{proof}
A pair shows quantum advantage when $\mathcal{F}_\ell>\frac{2}{3}$, i.e., $p^\ell>\frac{1}{3}$. As $\mathcal{F}_\ell$ decreases with $\ell$, every pair shows quantum advantage if and only if the pair with the lowest fidelity does. From Theorem~\ref{thm4}, the condition for RUDM is $p^{N-2}>\frac{1}{3}$, i.e., $p>3^{-1/(N-2)}$. In OUDM, the end-to-end pair has $N-1$ Werner links, and therefore it does not show quantum advantage if and only if $p^{N-1}\leq\frac{1}{3}$, i.e., $p\leq3^{-1/(N-1)}$. The two conditions are satisfied simultaneously exactly when Eq.~\eqref{eq:window} holds. Finally, $\frac{1}{N-1}<\frac{1}{N-2}$ and $3^{-x}$ is decreasing in $x$, which gives $3^{-1/(N-2)}<3^{-1/(N-1)}$. Hence, the range is non-empty.
\end{proof}

\begin{figure*}
	\centering
	\includegraphics[width=0.45\textwidth]{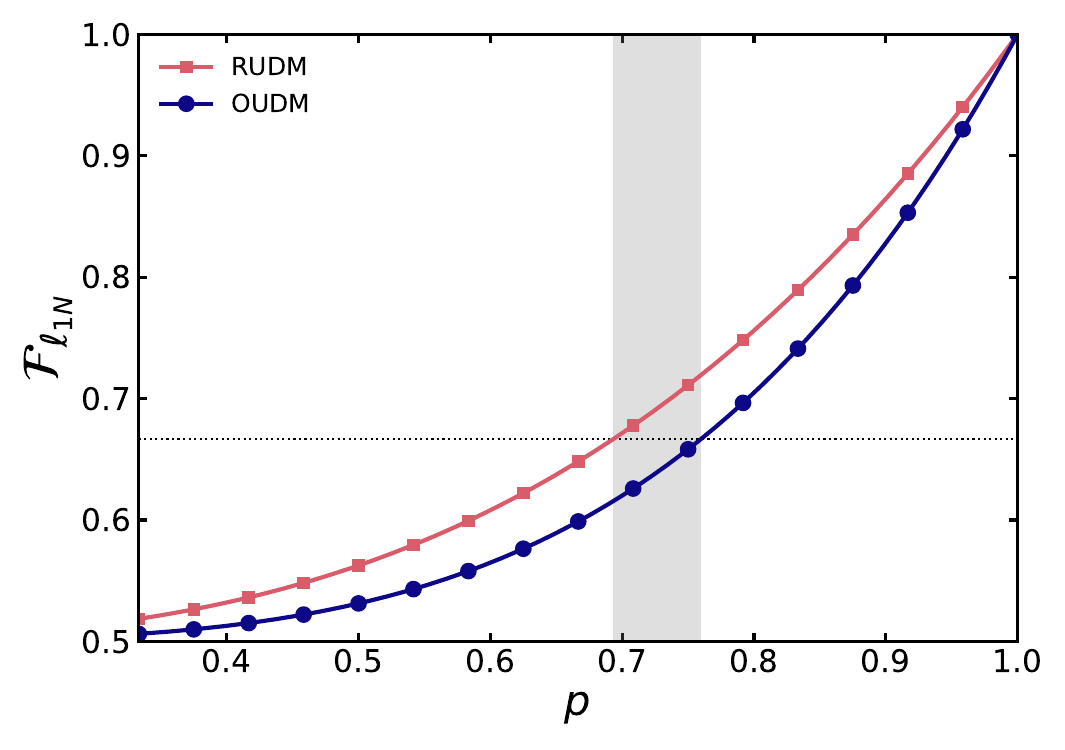} 
	\hfill
	\includegraphics[width=0.45\textwidth]{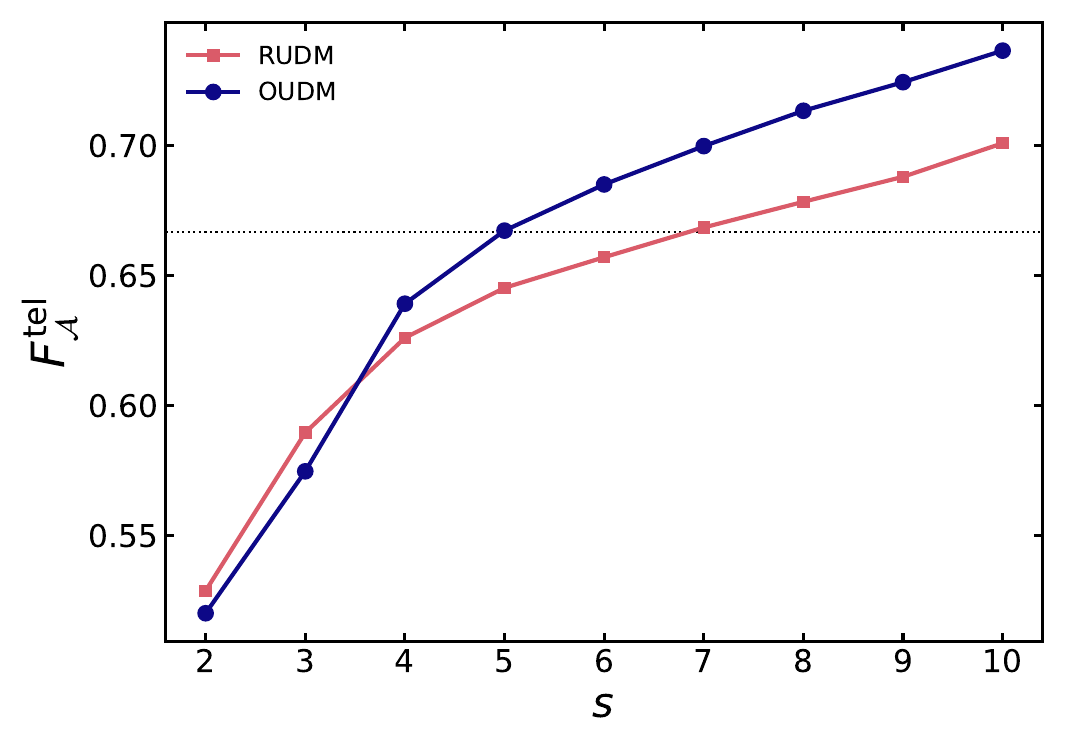} 
	
	\parbox{0.45\textwidth}{\centering (a) $N=5$}
	\hfill
	\parbox{0.45\textwidth}{\centering (b) $N=10$, $p=0.7$}
	\caption{(a) Teleportation fidelity of the end-to-end pair $(v_1,v_5)$ of $\mathcal{L}_Q(5)$ as a function of $p$, with $k_1k_2=6$ ME links in both models. The shaded region is the range of Corollary~\ref{cor1}, $0.6934<p\leq0.7598$, and the dotted line marks $\frac{2}{3}$. (b) Lowest value of $F^{\rm tel}_{\mathcal{A}}$ among all subsets $\mathcal{A}$ of $s$ nodes of $\mathcal{L}_Q(10)$, as a function of $s$, for $p=0.7$ with $k_1k_2=25$ ME links. The dotted line marks $\frac{2}{3}$. In OUDM, the single ME link left for the paths of length four is assigned to $(v_1,v_5)$.}
	\label{fig:secVI}
\end{figure*}

\noindent For $N=5$, Corollary~\ref{cor1} gives $0.6934<p\leq0.7598$, which is the shaded region in Fig.~\ref{fig:secVI}(a). The value $p=0.7$ of the above example lies in this range, since $\mathcal{F}_3=0.6715>\frac{2}{3}$ and $\mathcal{F}_4=0.62005<\frac{2}{3}$. The range becomes narrower as $N$ increases, e.g., $0.8717<p\leq0.8851$ for $N=10$. Therefore, this effect is most relevant for short chains.\\
Moreover, not only the range of $p$, but also the advantage of RUDM for the end-to-end pair decreases with $N$. From Theorem~\ref{thm4}, the path between $v_1$ and $v_N$ has $N-2$ Werner links in RUDM and $N-1$ in OUDM. Hence, the difference between their fidelities in the two models is
\begin{equation}
	\mathcal{F}_{N-2}-\mathcal{F}_{N-1}=\frac{1}{2}\,p^{N-2}(1-p).
	\label{eq:e2e_gap}
\end{equation}
For a fixed $p$, this difference decreases with $N$. For example, for $p=0.7$ the difference is $0.05145$ for $N=5$, but only $0.00865$ for $N=10$.\\
In a subset $\mathcal{A}$ of $s$ nodes, the end-to-end pair is only one of the $\binom{s}{2}$ pairs in Eq.~\eqref{eq:subset_fidelity}, and hence its contribution to $F^{\rm tel}_{\mathcal{A}}$ decreases as $s$ grows. Fig.~\ref{fig:secVI}(b) shows the lowest value of $F^{\rm tel}_{\mathcal{A}}$ among all subsets of $s$ nodes for $N=10$ and $p=0.7$. This value is higher in RUDM for $s=2$ and $3$, but higher in OUDM for $s\geq4$, i.e., the advantage of RUDM for the end-to-end pair matters only when a few users communicate.\\%
Thus, OUDM is preferable when the average performance of the whole network is the figure of merit. On the other hand, when the end nodes are required to communicate and $p$ lies in the range of Corollary~\ref{cor1}, RUDM provides quantum advantage to the end-to-end pair, which OUDM with the allocation of Theorem~\ref{thm2} does not, even though OUDM achieves the larger $\Ftel$.

\section{Conclusion}
\label{sec:conclusion}
\noindent In this work, we introduce the concept of positional entanglement distillation in a linear quantum repeater network. 
In particular where distillation should be performed and how the distilled links should be allocated among the users. To study this, we have introduced two models, which differ in the sequence of allocation. In RUDM, distillation is performed on a single edge, and every path crossing it receives an ME link, so that the location of distillation decides which paths are improved. In OUDM, distillation can be performed on any edge, with edges getting at most one ME link per session, so that the sequence of allocation decides which paths are improved.\\
Within each model, we have optimized the average teleportation fidelity. For RUDM, the central edge is optimal, while for OUDM, the ME links are assigned to the shortest paths first. With the same number of ME links, OUDM always gives an $\Ftel$ greater than or equal to that of RUDM (since RUDM placement is one of the possible placements of OUDM), and it never requires a higher distillation cost to reach the classical limit. Although we have optimized the average teleportation fidelity within each model, the question of how to maximize $\Ftel$ over all possible strategies remains open.\\
%
%
In practice, some users of the entire LQN are highly prioritized, and we may be interested in maximizing the average teleportation fidelity within the subset of these key users. In such a situation, we observe a clear tradeoff between the cardinality of the subsets and the proposed models. When the whole network is considered, OUDM maximizes the average performance, but RUDM performs better when the cardinality of the subset is smaller. In particular, in the case of end-to-end pairs (worst pairs), RUDM is a better strategy than OUDM. Moreover, in OUDM, the choice among the paths of equal length does not change $\Ftel$, but it decides which group of users is favoured. This highlights that the choice of positional entanglement distillation strategy should be considered not only in terms of the goal of maximizing average teleportation fidelity but also in terms of the network's priorities, user requirements, and fairness considerations.\\
%
%
Our results show that the placement of distillation and allocation of resource states play an important role in determining the resourcefulness of a linear quantum repeater network. Although OUDM provides better average performance across the entire network, the choice of strategy depends on which users need to be prioritized. Future investigations may explore more general allocation strategies that jointly optimize teleportation fidelity, distillation cost, and fairness among users.

\subsection*{Competing interests}
\noindent The authors declare no competing interests.
\subsection*{Data Availability Statement}
\noindent No datasets were generated or analyzed during the current study.
\subsection*{Disclosure of AI Statement}
\noindent The authors used Claude Opus 5.5 (Anthropic) during the preparation of this manuscript. After the first draft was completed, it was used as an initial reviewer to suggest proof strategies, to identify gaps in the proofs, and to draft and revise parts of the text. All proofs, calculations, and conclusions were independently verified by the authors, who take full responsibility for the content of the manuscript.
\section*{Acknowledgment}
\noindent S.R. would like to acknowledge DST-India for the INSPIRE Fellowship (IF220695) support. The authors also acknowledge Chittaranjan Hens and Aditi Bose for having useful discussions, which helped to improve the quality of the manuscript.

\bibliography{ref}

@article{PATI2007185,
title = {Probabilistic teleportation of a qudit},
journal = {Physics Letters A},
volume = {371},
number = {3},
pages = {185-189},
year = {2007},
issn = {0375-9601},
doi = {https://doi.org/10.1016/j.physleta.2007.07.016},
url = {https://www.sciencedirect.com/science/article/pii/S0375960107009966},
author = {Arun K. Pati and Pankaj Agrawal}
}

@article{purif_dur_review,
doi = {10.1088/0034-4885/70/8/R03},
url = {https://doi.org/10.1088/0034-4885/70/8/R03},
year = {2007},
month = {jul},
publisher = {},
volume = {70},
number = {8},
pages = {1381},
author = {Dür, W and Briegel, H J},
title = {Entanglement purification and quantum error correction},
journal = {Reports on Progress in Physics}
}

@article{mylavarapu2025,
  title = {Teleportation fidelity of quantum repeater networks},
  author = {Mylavarapu, Ganesh and Ghosh, Subrata and Hens, Chittaranjan and Chakrabarty, Indranil and Mitra, Subhadip},
  journal = {Phys. Rev. A},
  volume = {112},
  issue = {3},
  pages = {032618},
  numpages = {8},
  year = {2025},
  month = {Sep},
  publisher = {American Physical Society},
  doi = {10.1103/72jp-37k6},
  url = {https://link.aps.org/doi/10.1103/72jp-37k6}
}

@article{bennett1993teleporting,
  title={Teleporting an unknown quantum state via dual classical and Einstein-Podolsky-Rosen channels},
  author={Bennett, Charles H and Brassard, Gilles and Cr{\'e}peau, Claude and Jozsa, Richard and Peres, Asher and Wootters, William K},
  journal={Physical review letters},
  volume={70},
  number={13},
  pages={1895},
  year={1993},
  publisher={APS},
  doi = {10.1103/PhysRevLett.70.1895}
}

@article{bennett1996purification,
  title = {Purification of Noisy Entanglement and Faithful Teleportation via Noisy Channels},
  author = {Bennett, Charles H. and Brassard, Gilles and Popescu, Sandu and Schumacher, Benjamin and Smolin, John A. and Wootters, William K.},
  journal = {Phys. Rev. Lett.},
  volume = {76},
  issue = {5},
  pages = {722--725},
  numpages = {0},
  year = {1996},
  month = {Jan},
  publisher = {American Physical Society},
  doi = {10.1103/PhysRevLett.76.722},
  url = {https://link.aps.org/doi/10.1103/PhysRevLett.76.722}
}

@article{horodecki1996teleportation,
  title={Teleportation, Bell's inequalities and inseparability},
  author={Horodecki, Ryszard and Horodecki, Micha{\l} and Horodecki, Pawe{\l}},
  journal={Physics Letters A},
  volume={222},
  number={1-2},
  pages={21--25},
  year={1996},
  publisher={Elsevier},
  doi = {10.1016/0375-9601(96)00639-1}
}

@article{bennett2005remote,
  title={Remote preparation of quantum states},
  author={Bennett, Charles H and Hayden, Patrick and Leung, Debbie W and Shor, Peter W and Winter, Andreas},
  journal={IEEE Transactions on Information Theory},
  volume={51},
  number={1},
  pages={56--74},
  year={2005},
  publisher={IEEE},
  doi = {10.1109/TIT.2004.839476}
}

@article{pati2000minimum,
  title={Minimum classical bit for remote preparation and measurement of a qubit},
  author={Pati, Arun K},
  journal={Physical Review A},
  volume={63},
  number={1},
  pages={014302},
  year={2000},
  publisher={APS},
  doi = {10.1103/PhysRevA.63.014302}
}

@article{singh2024controlled,
  title={Controlled state reconstruction and quantum secret sharing},
  author={Singh, Pahulpreet and Chakrabarty, Indranil},
  journal={Physical Review A},
  volume={109},
  number={3},
  pages={032406},
  year={2024},
  publisher={APS},
  doi = {10.1103/PhysRevA.109.032406}
}

@article{ekert1991quantum,
  title={Quantum cryptography based on Bell’s theorem},
  author={Ekert, Artur K},
  journal={Physical review letters},
  volume={67},
  number={6},
  pages={661},
  year={1991},
  publisher={APS},
  doi = {10.1103/PhysRevLett.67.661}
}

@article{bennett1992communication,
  title={Communication via one-and two-particle operators on Einstein-Podolsky-Rosen states},
  author={Bennett, Charles H and Wiesner, Stephen J},
  journal={Physical review letters},
  volume={69},
  number={20},
  pages={2881},
  year={1992},
  publisher={APS},
  doi = {10.1103/PhysRevLett.69.2881}
}

@article{das2021qkd,
  title = {Universal Limitations on Quantum Key Distribution over a Network},
  author = {Das, Siddhartha and B\"auml, Stefan and Winczewski, Marek and Horodecki, Karol},
  journal = {Phys. Rev. X},
  volume = {11},
  issue = {4},
  pages = {041016},
  numpages = {38},
  year = {2021},
  month = {Oct},
  publisher = {American Physical Society},
  doi = {10.1103/PhysRevX.11.041016},
  url = {https://link.aps.org/doi/10.1103/PhysRevX.11.041016}
}

@article{briegel1998quantum,
  title={Quantum repeaters: the role of imperfect local operations in quantum communication},
  author={Briegel, H-J and D{\"u}r, Wolfgang and Cirac, Juan I and Zoller, Peter},
  journal={Physical Review Letters},
  volume={81},
  number={26},
  pages={5932},
  year={1998},
  publisher={APS},
  doi = {10.1103/PhysRevLett.81.5932}
}

@article{azuma2023quantum,
  title={Quantum repeaters: From quantum networks to the quantum internet},
  author={Azuma, Koji and Economou, Sophia E and Elkouss, David and Hilaire, Paul and Jiang, Liang and Lo, Hoi-Kwong and Tzitrin, Ilan},
  journal={Reviews of Modern Physics},
  volume={95},
  number={4},
  pages={045006},
  year={2023},
  publisher={APS},
  doi = {10.1103/RevModPhys.95.045006}
}

@article{duan2001long,
  title={Long-distance quantum communication with atomic ensembles and linear optics},
  author={Duan, L-M and Lukin, Mikhail D and Cirac, J Ignacio and Zoller, Peter},
  journal={Nature},
  volume={414},
  number={6862},
  pages={413--418},
  year={2001},
  publisher={Nature Publishing Group UK London},
  doi = {10.1038/35106500}
}

@article{ganguly2011entanglement,
  title={Entanglement witness operator for quantum teleportation},
  author={Ganguly, Nirman and Adhikari, Satyabrata and Majumdar, AS and Chatterjee, Jyotishman},
  journal={Physical Review Letters},
  volume={107},
  number={27},
  pages={270501},
  year={2011},
  publisher={APS},
  doi = {10.1103/PhysRevLett.107.270501}
}

@article{adhikari2008quantum,
  title={Quantum cloning, Bell's inequality and teleportation},
  author={Adhikari, Satyabrata and Ganguly, N and Chakrabarty, Indranil and Choudhury, BS},
  journal={Journal of Physics A: Mathematical and Theoretical},
  volume={41},
  number={41},
  pages={415302},
  year={2008},
  publisher={IOP Publishing},
  doi = {10.1088/1751-8113/41/41/415302}
}

@article{chakrabarty2010teleportation,
  title={Teleportation via a mixture of a two qubit subsystem of a N-qubit W and GHZ state},
  author={Chakrabarty, Indranil},
  journal={The European Physical Journal D},
  volume={57},
  number={2},
  pages={265--269},
  year={2010},
  publisher={Springer},
  doi = {10.1140/epjd/e2010-00017-8}
}

@article{mylavarapu2023entanglement,
  title = {Entanglement and {Teleportation} in a 1-{D} {Network} with {Repeaters}},
  url = {http://arxiv.org/abs/2306.01406},
  urldate = {2024-09-27},
  publisher = {arXiv},
  author = {Mylavarapu, Ganesh and Chakrabarty, Indranil and Mukherjee, Kaushiki and Huang, Minyi and Wu, Junde},
  month = jun,
  year = {2023},
  journal = {arXiv:2306.01406 [quant-ph]},
}

@article{sen2005entanglement,
  title={Entanglement swapping of noisy states: A kind of superadditivity in nonclassicality},
  author={Sen, Aditi and Sen, Ujjwal and Brukner, {\v{C}}aslav and Bu{\v{z}}ek, Vladim{\'\i}r and {\.Z}ukowski, Marek and others},
  journal={Physical Review A},
  volume={72},
  number={4},
  pages={042310},
  year={2005},
  publisher={APS},
  doi = {10.1103/PhysRevA.72.042310}
}

@article{gour2004remote,
  title={Remote preparation and distribution of bipartite entangled states},
  author={Gour, Gilad and Sanders, Barry C},
  journal={Physical review letters},
  volume={93},
  number={26},
  pages={260501},
  year={2004},
  publisher={APS},
  doi = {10.1103/PhysRevLett.93.260501}
}

@article{aspelmeyer2003long,
  title={Long-distance quantum communication with entangled photons using satellites},
  author={Aspelmeyer, Markus and Jennewein, Thomas and Pfennigbauer, Martin and Leeb, Walter R and Zeilinger, Anton},
  journal={IEEE Journal of Selected Topics in Quantum Electronics},
  volume={9},
  number={6},
  pages={1541--1551},
  year={2003},
  publisher={IEEE},
  doi = {10.1109/JSTQE.2003.820918}
}

@Article{bedingtonprogress,
    author={Bedington, Robert and Arrazola, Juan Miguel and Ling, Alexander},
    title={Progress in satellite quantum key distribution},
    journal={npj Quantum Information},
    year={2017},
    month={Aug},
    day={09},
    volume={3},
    number={1},
    pages={30},
    issn={2056-6387},
    doi={10.1038/s41534-017-0031-5}
}

@article{guerra2025entanglement,
  title = {Entanglement distribution in quantum networks via swapping of partially entangled states},
  url = {https://www.arxiv.org/abs/2508.04536},
  urldate = {2025-08-06},
  publisher = {arXiv},
  author={Guerra, Henrique and Sarubi, Tailan S and Chaves, Rafael and Maziero, Jonas},
  month = {august},
  year = {2025},
  journal = {arXiv:2508.04536 [quant-ph]},
}

@article{agrawal2002probabilistic,
  title={Probabilistic quantum teleportation},
  author={Agrawal, Pankaj and Pati, Arun K},
  journal={Physics Letters A},
  volume={305},
  number={1-2},
  pages={12--17},
  year={2002},
  publisher={Elsevier},
  doi = {10.1016/S0375-9601(02)01383-X}
}

@article{sohail2023teleportation,
  title={Teleportation of quantum coherence},
  author={Sohail and Pati, Arun K and Aradhya, Vijeth and Chakrabarty, Indranil and Patro, Subhasree},
  journal={Physical Review A},
  volume={108},
  number={4},
  pages={042620},
  year={2023},
  publisher={APS},
  doi = {10.1103/PhysRevA.108.042620}
}

@article{adhikari2010probabilistic,
author = {Adhikari, Satyabrata and Chakrabarty, Indranil and Agrawal, Pankaj},
title = {Probabilistic secret sharing through noisy quantum channel},
year = {2012},
issue_date = {March 2012},
publisher = {Rinton Press, Incorporated},
address = {Paramus, NJ},
volume = {12},
number = {3–4},
issn = {1533-7146},
journal = {Quantum Info. Comput.},
month = {mar},
pages = {253–261},
numpages = {9},
doi = {10.5555/2230976.2230981}
}

@article{bauml2015limitations,
  title={Limitations on quantum key repeaters},
  author={B{\"a}uml, Stefan and Christandl, Matthias and Horodecki, Karol and Winter, Andreas},
  journal={Nature communications},
  volume={6},
  number={1},
  pages={6908},
  year={2015},
  publisher={Nature Publishing Group UK London},
  doi = {10.1038/ncomms7908}
}

@article{chakrabarty2011deletion,
  title={Deletion, Bell’s inequality, teleportation},
  author={Chakrabarty, Indranil and Ganguly, Nirman and Choudhury, Binayak S},
  journal={Quantum Information Processing},
  volume={10},
  number={1},
  pages={27--32},
  year={2011},
  publisher={Springer},
  doi = {10.1007/s11128-010-0167-0}
}

@article{ghosal2025repeater,
  title = {Repeater-Based Quantum Communication Protocol: Maximizing Teleportation Fidelity with Minimal Entanglement},
  author = {Ghosal, Arkaprabha and Ghai, Jatin and Saha, Tanmay and Ghosh, Sibasish and Alimuddin, Mir},
  journal = {Phys. Rev. Lett.},
  volume = {134},
  issue = {16},
  pages = {160803},
  numpages = {7},
  year = {2025},
  month = {Apr},
  publisher = {American Physical Society},
  doi = {10.1103/PhysRevLett.134.160803},
  url = {https://link.aps.org/doi/10.1103/PhysRevLett.134.160803}
}

@article{neumann2025no,
  title = {No quantum advantage without classical communication: fundamental limitations of quantum networks},
  url = {http://arxiv.org/abs/2306.01406},
  urldate = {2025-03-12},
  publisher = {arXiv},
  author = {Neumann, Justus and Kondra, Tulja Varun and Hansenne, Kiara and Weinbrenner, Lisa T and Kampermann, Hermann and G{\"u}hne, Otfried and Bru{\ss}, Dagmar and Wyderka, Nikolai},
  month = mar,
  year = {2025},
  journal = {arXiv:2503.09473 [quant-ph]},
}

@article{sazim2013study,
  title={A study of teleportation and super dense coding capacity in remote entanglement distribution},
  author={Sazim, Sk and Chakrabarty, Indranil},
  journal={The European Physical Journal D},
  volume={67},
  number={8},
  pages={174},
  year={2013},
  publisher={Springer},
  doi = {10.1140/epjd/e2013-30746-9}
}

@article{Ferreira2024,
doi = {10.1088/2058-9565/ad7499},
year = {2024},
month = {sep},
publisher = {IOP Publishing},
volume = {9},
number = {4},
pages = {045041},
author = {Ferreira da Silva, Francisco and Avis, Guus and Slater, Joshua A and Wehner, Stephanie},
title = {Requirements for upgrading trusted nodes to a repeater chain over 900 km of optical fiber},
journal = {Quantum Science and Technology}
}

@article{deutsch1996,
  title = {Quantum Privacy Amplification and the Security of Quantum Cryptography over Noisy Channels},
  author = {Deutsch, David and Ekert, Artur and Jozsa, Richard and Macchiavello, Chiara and Popescu, Sandu and Sanpera, Anna},
  journal = {Phys. Rev. Lett.},
  volume = {77},
  issue = {13},
  pages = {2818--2821},
  numpages = {0},
  year = {1996},
  month = {Sep},
  publisher = {American Physical Society},
  doi = {10.1103/PhysRevLett.77.2818},
  url = {https://link.aps.org/doi/10.1103/PhysRevLett.77.2818}
}

@article{bennett1996error,
  title = {Mixed-state entanglement and quantum error correction},
  author = {Bennett, Charles H. and DiVincenzo, David P. and Smolin, John A. and Wootters, William K.},
  journal = {Phys. Rev. A},
  volume = {54},
  issue = {5},
  pages = {3824--3851},
  numpages = {0},
  year = {1996},
  month = {Nov},
  publisher = {American Physical Society},
  doi = {10.1103/PhysRevA.54.3824},
  url = {https://link.aps.org/doi/10.1103/PhysRevA.54.3824}
}

@article{Hu2021communication,
  title = {Long-Distance Entanglement Purification for Quantum Communication},
  author = {Hu, Xiao-Min and Huang, Cen-Xiao and Sheng, Yu-Bo and Zhou, Lan and Liu, Bi-Heng and Guo, Yu and Zhang, Chao and Xing, Wen-Bo and Huang, Yun-Feng and Li, Chuan-Feng and Guo, Guang-Can},
  journal = {Phys. Rev. Lett.},
  volume = {126},
  issue = {1},
  pages = {010503},
  numpages = {6},
  year = {2021},
  month = {Jan},
  publisher = {American Physical Society},
  doi = {10.1103/PhysRevLett.126.010503},
  url = {https://link.aps.org/doi/10.1103/PhysRevLett.126.010503}
}

@Article{Winnel2022,
author={Winnel, Matthew S.
and Guanzon, Joshua J.
and Hosseinidehaj, Nedasadat
and Ralph, Timothy C.},
title={Achieving the ultimate end-to-end rates of lossy quantum communication networks},
journal={npj Quantum Information},
year={2022},
month={Nov},
day={08},
volume={8},
number={1},
pages={129},
issn={2056-6387},
doi={10.1038/s41534-022-00641-0},
url={https://doi.org/10.1038/s41534-022-00641-0}
}

@Article{Chen2017,
author={Chen, Luo-Kan
and Yong, Hai-Lin
and Xu, Ping
and Yao, Xing-Can
and Xiang, Tong
and Li, Zheng-Da
and Liu, Chang
and Lu, He
and Liu, Nai-Le
and Li, Li
and Yang, Tao
and Peng, Cheng-Zhi
and Zhao, Bo
and Chen, Yu-Ao
and Pan, Jian-Wei},
title={Experimental nested purification for a linear optical quantum repeater},
journal={Nature Photonics},
year={2017},
month={Nov},
day={01},
volume={11},
number={11},
pages={695-699},
issn={1749-4893},
doi={10.1038/s41566-017-0010-6},
url={https://doi.org/10.1038/s41566-017-0010-6}
}

@article{bose1999purification,
  title = {Purification via entanglement swapping and conserved entanglement},
  author = {Bose, S. and Vedral, V. and Knight, P. L.},
  journal = {Phys. Rev. A},
  volume = {60},
  issue = {1},
  pages = {194--197},
  numpages = {0},
  year = {1999},
  month = {Jul},
  publisher = {American Physical Society},
  doi = {10.1103/PhysRevA.60.194},
  url = {https://link.aps.org/doi/10.1103/PhysRevA.60.194}
}

@article{pan1998experimental,
  title = {Experimental Entanglement Swapping: Entangling Photons That Never Interacted},
  author = {Pan, Jian-Wei and Bouwmeester, Dik and Weinfurter, Harald and Zeilinger, Anton},
  journal = {Phys. Rev. Lett.},
  volume = {80},
  issue = {18},
  pages = {3891--3894},
  numpages = {0},
  year = {1998},
  month = {May},
  publisher = {American Physical Society},
  doi = {10.1103/PhysRevLett.80.3891},
  url = {https://link.aps.org/doi/10.1103/PhysRevLett.80.3891}
}

@article{alimuddin2026entanglement,
  title={Entanglement-swapping measurements for deterministic entanglement distribution},
  author={Alimuddin, Mir and Kim, Jaemin and Ac{\'\i}n, Antonio and Zambrano, Leonardo},
  year={2026},
  url = {http://arxiv.org/abs/2601.08581},
  journal = {arXiv:2601.08581 [quant-ph]}
}

@article{roy2026teleportation,
  title={Teleportation fidelity of binary tree quantum repeater networks},
  author={Roy, Soumit and Miraj, Md Rahil and Hens, Chittaranjan and Mylavarapu, Ganesh and Ghosh, Subrata and Chakrabarty, Indranil},
  journal={Quantum Information Processing},
  volume={25},
  number={4},
  pages={101},
  year={2026},
  publisher={Springer},
  doi={10.1007/s11128-026-05124-1}
  }

@article{stephenson2020,
  title = {High-Rate, High-Fidelity Entanglement of Qubits Across an Elementary Quantum Network},
  author = {Stephenson, L. J. and Nadlinger, D. P. and Nichol, B. C. and An, S. and Drmota, P. and Ballance, T. G. and Thirumalai, K. and Goodwin, J. F. and Lucas, D. M. and Ballance, C. J.},
  journal = {Phys. Rev. Lett.},
  volume = {124},
  issue = {11},
  pages = {110501},
  numpages = {6},
  year = {2020},
  month = {Mar},
  publisher = {American Physical Society},
  doi = {10.1103/PhysRevLett.124.110501},
  url = {https://link.aps.org/doi/10.1103/PhysRevLett.124.110501}
}

@article{krutyanskiy2023,
  title = {Entanglement of Trapped-Ion Qubits Separated by 230 Meters},
  author = {Krutyanskiy, V. and Galli, M. and Krcmarsky, V. and Baier, S. and Fioretto, D. A. and Pu, Y. and Mazloom, A. and Sekatski, P. and Canteri, M. and Teller, M. and Schupp, J. and Bate, J. and Meraner, M. and Sangouard, N. and Lanyon, B. P. and Northup, T. E.},
  journal = {Phys. Rev. Lett.},
  volume = {130},
  issue = {5},
  pages = {050803},
  numpages = {7},
  year = {2023},
  month = {Feb},
  publisher = {American Physical Society},
  doi = {10.1103/PhysRevLett.130.050803},
  url = {https://link.aps.org/doi/10.1103/PhysRevLett.130.050803}
}

@Article{Krutyanskiy2019,
author={Krutyanskiy, V.
and Meraner, M.
and Schupp, J.
and Krcmarsky, V.
and Hainzer, H.
and Lanyon, B. P.},
title={Light-matter entanglement over 50{\thinspace}km of optical fibre},
journal={npj Quantum Information},
year={2019},
month={Aug},
day={27},
volume={5},
number={1},
pages={72},
issn={2056-6387},
doi={10.1038/s41534-019-0186-3},
url={https://doi.org/10.1038/s41534-019-0186-3}
}

@article{Krutyanskiy2023may,
  title = {Telecom-Wavelength Quantum Repeater Node Based on a Trapped-Ion Processor},
  author = {Krutyanskiy, V. and Canteri, M. and Meraner, M. and Bate, J. and Krcmarsky, V. and Schupp, J. and Sangouard, N. and Lanyon, B. P.},
  journal = {Phys. Rev. Lett.},
  volume = {130},
  issue = {21},
  pages = {213601},
  numpages = {7},
  year = {2023},
  month = {May},
  publisher = {American Physical Society},
  doi = {10.1103/PhysRevLett.130.213601},
  url = {https://link.aps.org/doi/10.1103/PhysRevLett.130.213601}
}

@article{Schupp2021,
  title = {Interface between Trapped-Ion Qubits and Traveling Photons with Close-to-Optimal Efficiency},
  author = {Schupp, J. and Krcmarsky, V. and Krutyanskiy, V. and Meraner, M. and Northup, T.E. and Lanyon, B.P.},
  journal = {PRX Quantum},
  volume = {2},
  issue = {2},
  pages = {020331},
  numpages = {16},
  year = {2021},
  month = {Jun},
  publisher = {American Physical Society},
  doi = {10.1103/PRXQuantum.2.020331},
  url = {https://link.aps.org/doi/10.1103/PRXQuantum.2.020331}
}

@Article{Bernien2013,
author={Bernien, H. 
and Hensen, B.
and Pfaff, W.
and Koolstra, G.
and Blok, M. S.
and Robledo, L.
and Taminiau, T. H.
and Markham, M.
and Twitchen, D. J.
and Childress, L.
and Hanson, R.},
title={Heralded entanglement between solid-state qubits separated by three metres},
journal={Nature},
year={2013},
month={May},
day={01},
volume={497},
number={7447},
pages={86-90},
issn={1476-4687},
doi={10.1038/nature12016},
url={https://doi.org/10.1038/nature12016}
}

@Article{Humphreys2018,
author={Humphreys, Peter C.
and Kalb, Norbert
and Morits, Jaco P. J.
and Schouten, Raymond N.
and Vermeulen, Raymond F. L.
and Twitchen, Daniel J.
and Markham, Matthew
and Hanson, Ronald},
title={Deterministic delivery of remote entanglement on a quantum network},
journal={Nature},
year={2018},
month={Jun},
day={01},
volume={558},
number={7709},
pages={268-273},
issn={1476-4687},
doi={10.1038/s41586-018-0200-5},
url={https://doi.org/10.1038/s41586-018-0200-5}
}

@Article{Lago-Rivera2021,
author={Lago-Rivera, Dario
and Grandi, Samuele
and Rakonjac, Jelena V.
and Seri, Alessandro
and de Riedmatten, Hugues},
title={Telecom-heralded entanglement between multimode solid-state quantum memories},
journal={Nature},
year={2021},
month={Jun},
day={01},
volume={594},
number={7861},
pages={37-40},
issn={1476-4687},
doi={10.1038/s41586-021-03481-8},
url={https://doi.org/10.1038/s41586-021-03481-8}
}

@Article{Liu2021,
author={Liu, Xiao
and Hu, Jun
and Li, Zong-Feng
and Li, Xue
and Li, Pei-Yun
and Liang, Peng-Jun
and Zhou, Zong-Quan
and Li, Chuan-Feng
and Guo, Guang-Can},
title={Heralded entanglement distribution between two absorptive quantum memories},
journal={Nature},
year={2021},
month={Jun},
day={01},
volume={594},
number={7861},
pages={41-45},
issn={1476-4687},
doi={10.1038/s41586-021-03505-3},
url={https://doi.org/10.1038/s41586-021-03505-3}
}

@Article{Ruskuc2025,
author={Ruskuc, A.
and Wu, C.-J.
and Green, E.
and Hermans, S. L. N.
and Pajak, W.
and Choi, J.
and Faraon, A.},
title={Multiplexed entanglement of multi-emitter quantum network nodes},
journal={Nature},
year={2025},
month={Mar},
day={01},
volume={639},
number={8053},
pages={54-59},
issn={1476-4687},
doi={10.1038/s41586-024-08537-z},
url={https://doi.org/10.1038/s41586-024-08537-z}
}

@article{Chin2007,
author = {Chin-Wen Chou  and Julien Laurat  and Hui Deng  and Kyung Soo Choi  and Hugues de Riedmatten  and Daniel Felinto  and H. Jeff Kimble },
title = {Functional Quantum Nodes for Entanglement Distribution over Scalable Quantum Networks},
journal = {Science},
volume = {316},
number = {5829},
pages = {1316-1320},
year = {2007},
doi = {10.1126/science.1140300},
URL = {https://www.science.org/doi/abs/10.1126/science.1140300}
}

@Article{Yuan2008,
author={Yuan, Zhen-Sheng
and Chen, Yu-Ao
and Zhao, Bo
and Chen, Shuai
and Schmiedmayer, J{\"o}rg
and Pan, Jian-Wei},
title={Experimental demonstration of a BDCZ quantum repeater node},
journal={Nature},
year={2008},
month={Aug},
day={01},
volume={454},
number={7208},
pages={1098-1101},
issn={1476-4687},
doi={10.1038/nature07241},
url={https://doi.org/10.1038/nature07241}
}

@Article{Yu2020,
author={Yu, Yong
and Ma, Fei
and Luo, Xi-Yu
and Jing, Bo
and Sun, Peng-Fei
and Fang, Ren-Zhou
and Yang, Chao-Wei
and Liu, Hui
and Zheng, Ming-Yang
and Xie, Xiu-Ping
and Zhang, Wei-Jun
and You, Li-Xing
and Wang, Zhen
and Chen, Teng-Yun
and Zhang, Qiang
and Bao, Xiao-Hui
and Pan, Jian-Wei},
title={Entanglement of two quantum memories via fibres over dozens of kilometres},
journal={Nature},
year={2020},
month={Feb},
day={01},
volume={578},
number={7794},
pages={240-245},
issn={1476-4687},
doi={10.1038/s41586-020-1976-7},
url={https://doi.org/10.1038/s41586-020-1976-7}
}

@article{maiti2026,
  title = {Requirements for Teleportation in an Intercity Quantum Network},
  url = {https://arxiv.org/abs/2602.04869},
  publisher = {arXiv},
  author = {Soubhadra Maiti and Guus Avis and Sounak Kar and Stephanie Wehner},
  year = {2026},
  journal = {arXiv:2602.04869 [quant-ph]},
}

@article{patro2017non,
  title={Non-negativity of conditional von Neumann entropy and global unitary operations},
  author={Patro, Subhasree and Chakrabarty, Indranil and Ganguly, Nirman},
  journal={Physical Review A},
  volume={96},
  number={6},
  pages={062102},
  year={2017},
  publisher={APS},
  doi = {10.1103/PhysRevA.96.062102}
}

@article{bose1998multiparticle,
  title={Multiparticle generalization of entanglement swapping},
  author={Bose, Sougato and Vedral, Vlatko and Knight, Peter L},
  journal={Physical Review A},
  volume={57},
  number={2},
  pages={822},
  year={1998},
  publisher={APS},
  doi = {10.1103/PhysRevA.57.822}
}

@article{roy2026enhancing,
  title = {Enhancing the teleportation fidelity of a quantum network using purification},
  url = {http://arxiv.org/abs/2606.18743},
  publisher = {arXiv},
  author = {Roy, Soumit and Mondal, Md Sohel and Santra, Siddhartha and Chakrabarty, Indranil},
  year = {2026},
  journal = {arXiv:2606.18743 [quant-ph]},
}

@article{BENNETT20147,
title = {Quantum cryptography: Public key distribution and coin tossing},
journal = {Theoretical Computer Science},
volume = {560},
pages = {7-11},
year = {2014},
note = {Theoretical Aspects of Quantum Cryptography – celebrating 30 years of BB84},
issn = {0304-3975},
doi = {https://doi.org/10.1016/j.tcs.2014.05.025},
url = {https://www.sciencedirect.com/science/article/pii/S0304397514004241},
author = {Charles H. Bennett and Gilles Brassard}
}

@article{Bennett1992qkd,
  title = {Quantum cryptography using any two nonorthogonal states},
  author = {Bennett, Charles H.},
  journal = {Phys. Rev. Lett.},
  volume = {68},
  issue = {21},
  pages = {3121--3124},
  numpages = {0},
  year = {1992},
  month = {May},
  publisher = {American Physical Society},
  doi = {10.1103/PhysRevLett.68.3121},
  url = {https://link.aps.org/doi/10.1103/PhysRevLett.68.3121}
}

@article{jiang2009quantum,
  title={Quantum repeater with encoding},
  author={Jiang, Liang and Taylor, Jacob M and Nemoto, Kae and Munro, William J and Van Meter, Rodney and Lukin, Mikhail D},
  journal={Physical Review A—Atomic, Molecular, and Optical Physics},
  volume={79},
  number={3},
  pages={032325},
  year={2009},
  publisher={APS},
  url={https://journals.aps.org/pra/abstract/10.1103/PhysRevA.79.032325}
}

@article{munro2010quantum,
  title={From quantum multiplexing to high-performance quantum networking},
  author={Munro, WJ and Harrison, KA and Stephens, AM and Devitt, SJ and Nemoto, Kae},
  journal={Nature Photonics},
  volume={4},
  number={11},
  pages={792--796},
  year={2010},
  publisher={Nature Publishing Group UK London},
  url={https://doi.org/10.1038/nphoton.2010.213}
}

@article{fowler2010surface,
  title = {Surface Code Quantum Communication},
  author = {Fowler, Austin G. and Wang, David S. and Hill, Charles D. and Ladd, Thaddeus D. and Van Meter, Rodney and Hollenberg, Lloyd C. L.},
  journal = {Phys. Rev. Lett.},
  volume = {104},
  issue = {18},
  pages = {180503},
  numpages = {4},
  year = {2010},
  month = {May},
  publisher = {American Physical Society},
  doi = {10.1103/PhysRevLett.104.180503},
  url = {https://link.aps.org/doi/10.1103/PhysRevLett.104.180503}
}

@article{munro2012quantum,
  title={Quantum communication without the necessity of quantum memories},
  author={Munro, William J and Stephens, Ashley M and Devitt, Simon J and Harrison, Keith A and Nemoto, Kae},
  journal={Nature Photonics},
  volume={6},
  number={11},
  pages={777--781},
  year={2012},
  publisher={Nature Publishing Group UK London},
  url={https://doi.org/10.1038/nphoton.2012.243}
}

@article{kok2003construction,
  title={Construction of a quantum repeater with linear optics},
  author={Kok, Pieter and Williams, Colin P and Dowling, Jonathan P},
  journal={Physical Review A},
  volume={68},
  number={2},
  pages={022301},
  year={2003},
  publisher={APS},
  url={https://journals.aps.org/pra/abstract/10.1103/PhysRevA.68.022301}
}

@article{Forbes2025,
doi = {10.1088/1361-6633/adf85e},
url = {https://doi.org/10.1088/1361-6633/adf85e},
year = {2025},
month = {aug},
publisher = {IOP Publishing},
volume = {88},
number = {8},
pages = {086002},
author = {Forbes, Imogen and Ghafari, Farzad and Deacon, Edward C R and Singh, Sukhjit P and Lavie, Emilien and Yard, Patrick and Shaw, Reece D and Laing, Anthony and Tischler, Nora},
title = {Heralded generation of entanglement with photons},
journal = {Reports on Progress in Physics}
}

@article{Perseguers2013,
doi = {10.1088/0034-4885/76/9/096001},
url = {https://doi.org/10.1088/0034-4885/76/9/096001},
year = {2013},
month = {sep},
publisher = {IOP Publishing},
volume = {76},
number = {9},
pages = {096001},
author = {Perseguers, S and Lapeyre, G J and Cavalcanti, D and Lewenstein, M and Acín, A},
title = {Distribution of entanglement in large-scale quantum networks},
journal = {Reports on Progress in Physics}
}

\end{document}